\documentclass[a4paper]{Microsoft}
\usepackage{amsfonts}
\usepackage[version=4]{mhchem}
\usepackage[capitalise]{cleveref}
\usepackage[acronym]{glossaries}
\usepackage{tabularx}
\usepackage[normalem]{ulem}
\usepackage{titletoc}
\titlecontents{sisection}[1.8em]{\addvspace{0.65\baselineskip}\bfseries}
    {\contentslabel{1.8em}}{}{\hfill\contentspage}
\titlecontents{sisubsection}[4.4em]{}{\contentslabel{2.6em}}{}
    {\titlerule*[0.6em]{.}\contentspage}
\titlecontents{sisubsubsection}[0pt]{}{}{}{}
\titlecontents{siparagraph}[0pt]{}{}{}{}
\titlecontents{sisubparagraph}[0pt]{}{}{}{}
\usepackage{siunitx}
\DeclareSIUnit{\atom}{atom}
\renewcommand{\ParagraphFont}{\normalfont\fontsize{11}{13.2}\selectfont\bfseries}
\glsdisablehyper

\begin{document}

\title{\mgtwo: Inverse design of inorganic materials with up to 100 atoms}
\author[1,*]{Daniel Z\"ugner}
\author[1,*]{Andrew Fowler}
\author[1]{Max Gro{\ss}mann}
\author[1]{Daniel de Souza}
\author[2]{Bastiaan S. Veeling}
\author[2]{Cristiana Diaconu}
\author[2]{Arnab Mondal}
\author[2]{Yuhyun Cha}
\author[2]{Rui Jiao}
\author[1]{Yeqi Bai}
\author[1]{Fabian L. Thiemann}
\author[1]{Rafa{\l} Karczewski}
\author[1]{Rianne van den Berg}
\author[1]{Luigi Carratino}
\author[2]{Maik Riechert}
\author[1]{Hannes Schulz}
\author[1]{Deniz Gunceler}
\author[2]{Ryota Tomioka}
\author[1]{Roberto Sordillo}
\author[1]{Rosa De Rosa}
\author[1]{Shoko Ueda}
\author[2]{Tian Xie}
\author[1,*]{Claudio Zeni}
\author[1,*]{Robert Pinsler}

\affil[*]{Equal contribution}
\affil[1]{Microsoft Research AI for Science}
\affil[2]{Work done at Microsoft Research AI for Science}

\newcommand{\mgone}{\mbox{MatterGen}\xspace}
\newcommand{\mgtwo}{\mbox{MatterGen2}\xspace}
\newcommand{\done}{\mbox{Alex-MP-20}\xspace}
\newcommand{\dtwo}{\mbox{MH-26}\xspace}
\newcommand{\dtworef}{\mbox{MH-26-ref}\xspace}

\newacronym{DFT}{DFT}{density functional theory}
\newacronym{DFPT}{DFPT}{density functional perturbation theory}

\newacronym{BEC}{BEC}{Born effective charge}
\newacronym{CIF}{CIF}{crystallographic information file}
\newacronym{MLIP}{MLIP}{machine learning interatomic potential}
\newacronym{ICSD}{ICSD}{Inorganic Crystal Structure Database}
\newacronym{PBE}{PBE}{Perdew--Burke--Ernzerhof}
\newacronym{DiT}{DiT}{diffusion transformer}
\newacronym{SUN}{S.U.N.}{stable, unique, and novel}
\newcommand{\sunx}{\mbox{$\times$-}\gls{SUN}\xspace}
\newcommand{\sunxt}{\mbox{$\times$-}\gls{SUN}T.\xspace}
\newacronym{MP}{MP}{Materials Project}
\newacronym{MAE}{MAE}{mean absolute error}
\newacronym{MLP}{MLP}{multilayer perceptron}
\newacronym{CTMC}{CTMC}{continuous-time Markov chain}
\newacronym{SDE}{SDE}{stochastic differential equation}
\newacronym{GGA}{GGA}{generalized gradient approximation}
\newacronym{OQMD}{OQMD}{Open Quantum Materials Database}
\newacronym{CAMD}{CAMD}{Computational Autonomy for Materials Discovery}
\newacronym{VASP}{VASP}{Vienna Ab initio Simulation Package}
\newacronym{PAW}{PAW}{projector augmented wave}
\newacronym{D3PM}{D3PM}{discrete denoising diffusion probabilistic model}
\newacronym{FIRE}{FIRE}{fast inertial relaxation engine}
\newacronym{LBFGS}{L-BFGS}{limited-memory Broyden--Fletcher--Goldfarb--Shanno}
\newacronym{MDR}{MDR}{Materials Data Repository}
\newacronym{FCC}{FCC}{face-centered cubic}

\maketitle

\begin{abstract}
Generative models promise to accelerate materials discovery by directly proposing candidates that meet target properties. Yet most existing models struggle to generate stable, symmetric structures with more than 20 atoms, restricting the potential search space. We present \mgtwo, a diffusion model for generating highly symmetric structures with up to 100 atoms that is adaptable to inverse design tasks via iterative fine-tuning. Compared with \mgone, our model is trained on 3.8 times as many structures and has a more expressive architecture with ten times as many parameters, yet generates structures almost 70 times faster. In contrast to other generative models, \mgtwo generates structures with more than 20 atoms of which, on average, 20\% meet our stability, uniqueness, and novelty criteria. These criteria require symmetry and reduce overcounting of alloys of known structures as novel. We also demonstrate that \mgtwo explores materials beyond the reach of element substitution by proposing stable structures from more than 8,000 novel structure prototypes. Finally, we show that \mgtwo's performance in unconditional generation transfers to inverse design. When steered towards materials with both a wide band gap and a high dielectric constant, the model generates 260 structures that meet our criteria and satisfy the targets when validated with first-principles calculations. This results in a nine-fold increase over the number of structures we found by screening our training data.
\end{abstract}

\section{Introduction}

The discovery of new functional materials drives technological advances in a wide range of applications, including energy storage \cite{armand2008building}, catalysis \cite{corma1997microporous}, and semiconductors \cite{sze2021physics}. Due to the vast search space, finding such materials through experiments alone remains slow and costly. Progress in \glspl{MLIP} combined with materials candidates from open databases \cite{jain2013commentary, saal2013materials, schmidt2024improving}, element substitution \cite{hautier2011data, wang2021predicting, negishi2026substitution}, and random structure search \cite{pickard2011ab} has enabled high-throughput computational screening \cite{merchant2023scaling,chen2024accelerating,li2025probing}. However, such screening approaches cannot be efficiently steered towards materials with desired properties. Inverse design aims to overcome this limitation by directly generating candidates that satisfy target property constraints.   

Generative models for materials have shown promise in tackling various inverse design tasks \cite{debreuck2025generative, choi2026ai}, but most fail to generate stable, symmetric structures with more than 20 atoms \cite{zeni2025generative, jiao2023crystal, hollmer2025open, xu2025plaid++, park2026guiding}. These models would therefore miss industrially relevant materials with larger primitive unit cells, such as the permanent magnet \ce{Nd2Fe14B} ($\mathrm{P4_2/mnm}$, 68 atoms) \cite{sagawa1984new, herbst1984relationships} and the solid-state laser host \ce{Y3Al5O12} ($\mathrm{Ia\bar{3}}d$, 80 atoms) \cite{geusic1964laser, euler1965oxygen}. A major challenge in generating larger structures is that it becomes increasingly hard to arrange atoms in three-dimensional space to create symmetric (i.e., non-triclinic) structures as the number of atoms increases \cite{zeni2025generative, krass2026glass}. The lack of symmetry is problematic because triclinic structures are rare among experimentally characterized materials. For instance, in the \gls{ICSD} \cite{zagorac2019recent}, only 5\% of experimentally determined structures are triclinic. A second challenge is the lack of training data, as standard benchmark datasets like MP-20 \cite{jain2013commentary, xie2021crystal} or MPTS52 \cite{Baird2022} only contain relatively small structures.

Several approaches have been proposed to address the difficulty generative models have in generating symmetric structures \cite{jiao2024space, krass2026glass, martirossyanframework, symmcd, debreuck2026generative}. Typically, these methods constrain the generative model to operate in a space group selected before denoising \cite{jiao2024space, martirossyanframework, symmcd}. While such approaches address the issue of symmetry by construction, they come with their own challenges. For instance, \citet{jiao2024space} need to pre-assign all atoms to their Wyckoff positions at the start of generation, shifting considerable complexity to an un-learned initialization stage. \citet{symmcd} report lower structural validity for SymmCD than for their baselines, possibly because its asymmetric-unit representation leaves interatomic distances implicit.

In this work, we present \mgtwo, a diffusion model that generates highly symmetric structures with up to 100 atoms and can be adapted to various inverse design tasks via iterative fine-tuning. Instead of enforcing symmetry through constraints, we directly address the root cause of low symmetry by extending the widely used \mgone framework \cite{zeni2025generative} via a more expressive model architecture and a substantially larger training dataset. Our technical contributions are as follows:

\begin{itemize}
    \item To generate substantially more symmetric structures, we combine a more expressive transformer architecture with a sampler that sharpens atom positions and resamples element identities to correct earlier mistakes \cite{azangulov2026parallel,wang2025remasking}. Despite having ten times as many parameters, \mgtwo generates structures almost 70 times faster than \mgone.
    \item We curate \dtworef (MatterHull 2026-reference), a reference dataset of 6.2M structures. Its training subset \dtwo (MatterHull 2026) contains 2.3M structures with up to 100 atoms, 3.8 times as many as the \done training set \cite{zeni2025generative}.
    \item We use iterative fine-tuning to steer the model towards multiple property constraints, alternating between conditional sampling, filtering for \gls{SUN} structures that meet the targets, and re-training on them.
    \item We introduce \sunx (cross-system \gls{SUN}), a stricter evaluation metric to avoid overestimating how many generated structures are counted as stable and novel \cite{cheetham2024artificial, leeman2024challenges}. For instance, \sunx reduces the risk of counting alloys of known structures as novel (\cref{app:novelty-uniqueness}).
\end{itemize}

To demonstrate the capabilities of \mgtwo, we evaluate the model on three key tasks:
\begin{itemize}
    \item \textbf{Unconditional generation} (\cref{sec:unconditional}). \mgtwo retains high symmetry up to 100 atoms, whereas other generative models lose symmetry beyond 20 atoms. On average, 20\% of its generated structures with more than 20 atoms meet our \sunx criteria.
    \item \textbf{Structure prototypes} (\cref{sec:prototypes}). Unlike element substitution, generative models can propose new structure prototypes. After fine-tuning, \mgtwo finds more than twice as many prototypes as \mgone, and more than 8,000 at scale under our \sunx criteria. Each new prototype can serve as a template for element substitution, expanding the space of candidates for screening.
    \item \textbf{Multi-property inverse design} (\cref{sec:multi-prop}). Iterative fine-tuning steers \mgtwo towards materials that satisfy multiple property constraints at once. As an example, we search for high-$\kappa$ dielectrics, which combine a wide band gap with a high dielectric constant. Of the 10,240 generated candidates, 260 meet our \sunx criteria and satisfy the targets in \gls{DFT} calculations. This is more than nine times as many as we found by screening \dtwo with our property predictors and validating the candidates with \gls{DFT}.
\end{itemize}

\begin{figure}[!htp]
    \centering
    \includegraphics[width=\linewidth]{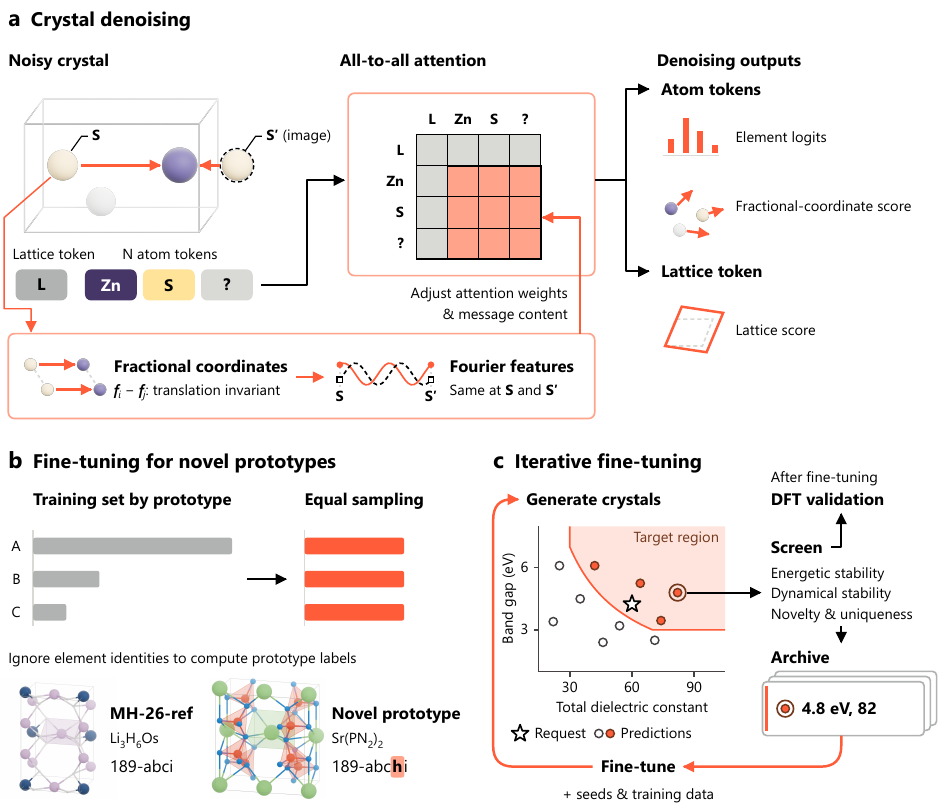}
    \caption{\textbf{How \mgtwo denoises crystals and searches for new materials.}
    \textbf{(a)} Global attention connects all atom tokens and the lattice token. Fourier features of pairwise fractional displacements are invariant to global translation and the choice of periodic image (\ce{S} or \ce{S}$'$). These features adjust the attention score and value for each atom pair (orange entries).
    \textbf{(b)} We weight \dtwo structures by inverse prototype frequency to sample prototypes equally during fine-tuning. Labels use space group and occupied Wyckoff positions, ignoring element identities. Both crystals shown share space group $189$, but only the generated \ce{Sr(PN2)2} occupies position $h$. Its prototype is absent from \dtworef.
    \textbf{(c)} The star marks a property request ($4.25$~eV, $60$); dots show predictions after MatterSim relaxation. In the shaded target region, we use MatterSim energies and phonons to check stability and structure matching to test novelty and uniqueness. We archive accepted crystals with their predicted properties for the next fine-tuning round.}
    \label{fig:methods-overview}
\end{figure}

\section{Model overview} \label{sec:overview}

\mgtwo builds on the diffusion framework of \mgone \cite{zeni2025generative}. It represents an inorganic crystal structure by the element identities of its atoms, their fractional coordinates, and the periodic lattice. During training, we gradually corrupt structures by masking elements and adding noise to coordinates and lattice, and learn a denoiser to reverse this corruption. To generate a structure, the model starts from a fully corrupted one and removes the corruption over a series of sampling steps (\cref{app:model-architecture,app:model-diffusion}). As in \mgone, we first train an unconditional base model, then fine-tune it to steer generation towards finding novel stable materials with targeted properties. The model remains invariant to global translations, invariant to the choice of periodic image for each atom, and equivariant to permutations of the atoms. To handle global rotations, we retain the rotation-invariant lattice representation of \mgone.

To generate structures with up to 100 atoms, we modify \mgone's architecture, diffusion processes, and reverse sampling process. We replace the original GemNet message-passing backbone \cite{gasteiger2021gemnet} with a \gls{DiT} \cite{peebles2023scalable} whose global attention incorporates periodic relative geometry through learned atom-pair features (\cref{fig:methods-overview}(a)). Combined with fewer, size-dependent sampling steps, size-aware batching, and reduced-precision inference, the new architecture lets \mgtwo generate structures almost 70 times faster than \mgone, even though its more expressive denoiser has ten times as many parameters (\cref{tab:sampling-speed}).

We modify the reverse sampling process in two ways to increase the symmetry of generated structures. First, we sharpen the sampling of fractional coordinates by amplifying the denoiser's output, which moves atoms towards more probable arrangements. The amplification is analogous to inference-time rescaling strategies used in other geometric generative models \cite{miller2024flowmm,yim2023se3}. Second, a Gibbs-inspired corrector revisits previously assigned element identities to fix early mistakes and incompatible assignments from unmasking several atoms in parallel \cite{azangulov2026parallel,wang2025remasking}. See \cref{app:model-sampling,app:unconditional-ablations} for details and ablations, respectively.

To demonstrate how \mgtwo can be adapted to downstream tasks, we fine-tune it in two settings: to search for novel structure prototypes and to design materials that meet multiple property constraints. For the prototype search, we fine-tune the base model by sampling each training prototype with equal probability (\cref{fig:methods-overview}(b)). To steer \mgtwo towards multiple property constraints at once, we use an iterative fine-tuning approach (\cref{app:iterative-finetuning}) similar to reinforced self-training \cite{gulcehre2023reinforced} and earlier work in molecular design \cite{segler2018generating, brown2019guacamol}. First, we label the training data with property predictors (\cref{app:property-predictors}) and fine-tune on the structures that meet the property thresholds. During each iteration, we then generate and screen candidates, add those that pass all filters to the fine-tuning data, and continue fine-tuning the model (\cref{fig:methods-overview}(c)).

\section{Generating structures with up to 100 atoms} \label{sec:unconditional}

While many known materials have large unit cells, current generative models rarely produce stable, symmetric structures beyond 20 atoms \cite{zeni2025generative,jiao2023crystal,hollmer2025open,xu2025plaid++,park2026guiding}. Here, we evaluate unconditional generation performance for structures with up to 100 atoms and show that \mgtwo overcomes this limitation. We train the \mgtwo base model on \dtwo, a new dataset of 2.3M stable\footnote{For \dtwo, we apply an energy-above-hull threshold of $0.1$~eV/atom, increased to $1$~eV/atom for experimental structures reported in \gls{ICSD}. Evaluation uses the stricter $0.1$~eV/atom threshold throughout.}, unique structures with up to 100 atoms, 3.8 times larger than \done \cite{zeni2025generative} (0.6M structures with up to 20 atoms). We exclude triclinic structures from \dtwo, unless they have been experimentally verified, e.g., structures in \gls{ICSD} (\cref{app:train-ref-data}).

\begin{figure}[!t]
    \centering
    \includegraphics[width=16cm]{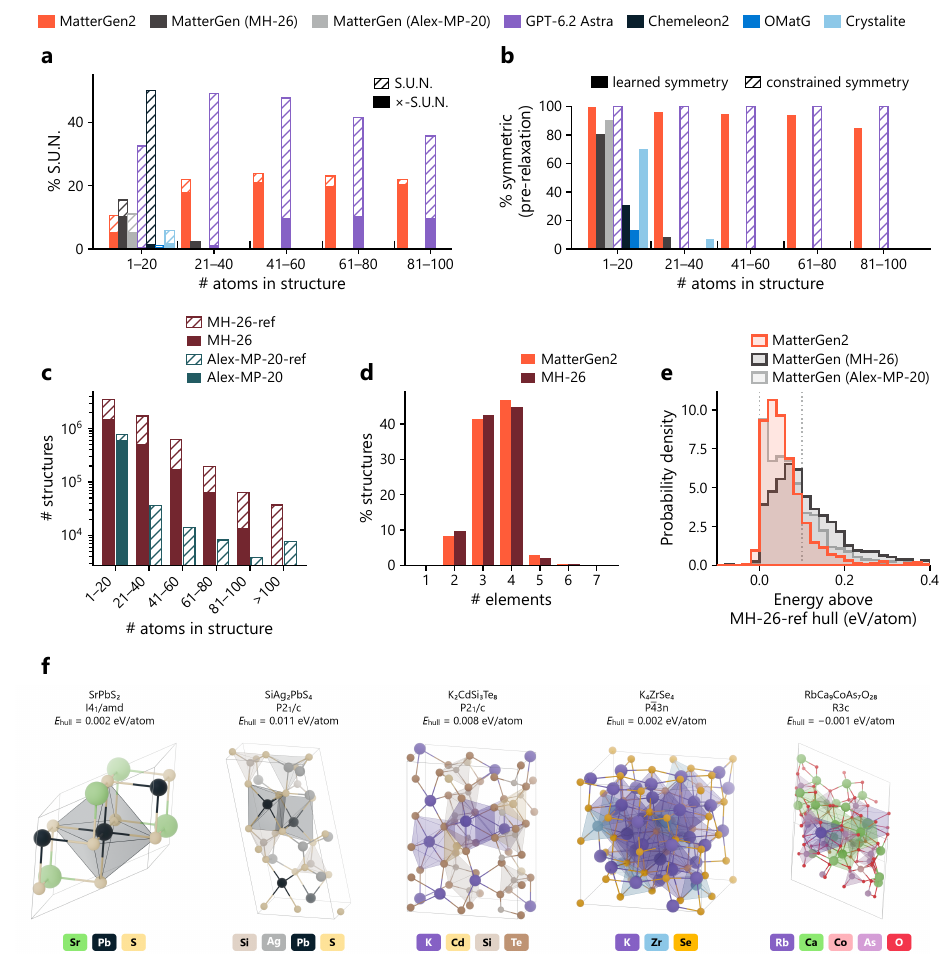}
    \caption{
    \textbf{Generating stable, unique, and novel structures with up to 100 atoms.}
    \textbf{(a)} Fraction of \gls{SUN} (solid and hatched) and \sunx (solid) structures for \mgtwo and the baselines, binned by number of atoms.
    \textbf{(b)} Percentage of non-triclinic structures as sampled by the models in (a), binned by number of atoms. Hatched bars mark GPT-6.2 Astra, whose symmetry is constrained by construction (atoms placed on the Wyckoff positions of a chosen space group); solid bars mark symmetry learned by the models.
    \textbf{(c)} Number of structures in \dtwo (solid) and \dtworef (hatched), and in \done (solid) and its reference dataset Alex-MP-20-ref (hatched), binned by number of atoms. \dtwo and \done are the training splits of the reference datasets.
    \textbf{(d)} Distribution of the number of elements in structures generated by \mgtwo compared with \dtwo.
    \textbf{(e)} Distribution of the \gls{DFT} energy above the \dtworef hull for structures generated by \mgtwo and \mgone trained on \done (light gray) and on \dtwo (dark gray).
    For (d) and (e), we generated 1,024 structures per model, with atom counts sampled from the empirical distribution of \dtwo.
    \textbf{(f)} One cherry-picked \sunx structure generated by \mgtwo per atom-count bin, along with its reduced formula, space group, and \gls{DFT} energy above the hull.
    }
    \label{fig:unconditional_generation}
\end{figure}

To assess generation performance, we measure the fraction of generated structures that are stable, unique, and novel (\gls{SUN}), with a stricter definition of stability than the original \gls{SUN} metric \cite{zeni2025generative}. To reduce the number of falsely identified stable structures, our definition of stability includes structural criteria in addition to a DFT energy filter of $0.1$~eV/atom above the convex hull: a stable structure must be symmetric (i.e., non-triclinic), have non-overlapping atoms, and have three-dimensional connectivity, i.e., its geometric nearest-neighbor graph is periodically connected in all three dimensions (\cref{app:stability}). In addition, stable structures must not gain spurious stability from the scheme that mixes \gls{PBE} \cite{perdew1996pbe} and \gls{PBE}+U energies (\cref{app:stability,app:plus-u-anion-validity}). We refer to structures that satisfy all of these criteria as \emph{(meta-)stable}. Compared to \dtwo, \dtworef also contains the held-out validation and test structures, structures with more than 100 atoms in the unit cell, unstable structures, and ordered and disordered structures from \gls{ICSD} (\cref{fig:unconditional_generation}(c) and \cref{app:train-ref-data}). A structure is \emph{unique} if it does not match any other generated structure, and \emph{novel} if it does not match any structure in \dtworef. While the disorder-aware structure matcher of \mgone only matched structures with identical compositions (near-identical for disordered structures), we here allow it to also match structures in the same chemical system whose compositions differ only in the ratio of mutually substitutable elements (\cref{app:novelty-uniqueness}). The extended matcher prevents such trivial compositional variants of the same structure from being counted as different. However, a structure with many elements can still be a compositional variant of a known structure in a smaller chemical system. For example, replacing some Fe atoms in a known stable Ni--Fe alloy with Cr can easily produce a stable Ni--Cr--Fe alloy with the same structural framework. To diagnose how models achieve high \gls{SUN} rates, we therefore also report the stricter \sunx metric, which additionally matches structures across nested chemical systems (\cref{app:novelty-uniqueness}).

We compare \mgtwo with five specialized generative models and one general-purpose large language model (\cref{app:unconditional}). The first two baselines are \mgone \cite{zeni2025generative} trained on \done and on \dtwo, denoted \mgone (\done) and \mgone (\dtwo). Together, they separate the effects of model and data improvements. We further compare against OMatG \cite{hollmer2025open}, Chemeleon2 \cite{park2026guiding}, and Crystalite \cite{veljkovic2026crystalite}, which were trained on datasets with at most 20 atoms per structure (\cref{app:unconditional}). As a non-specialized baseline, we prompt GPT-6.2 Astra \cite{openai2026gpt62} to design structures directly. GPT-6.2 Astra is told to generate \gls{SUN} structures and can write and run its own code, but cannot use other generative models or web search. Each model generates 1,024 structures per evaluated atom-count bin (\cref{app:num-atoms-dist}). 

\mgtwo achieves high \gls{SUN} rates across all structure sizes, and outperforms all other generative models above 20 atoms (\cref{fig:unconditional_generation}(a); we discuss GPT-6.2 Astra separately below). In fact, the \gls{SUN} rate of \mgtwo doubles from 10.5\% in the 1--20 atom-count bin to 21.9--23.9\% in the larger bins, while the performance of the other generative models drops to at most 2.4\%. We attribute \mgtwo's high \gls{SUN} rates for large structures to its ability to generate symmetric structures at these sizes (\cref{fig:unconditional_generation}(b)). \mgtwo's fraction of symmetric structures decreases only from 99.5\% in the 1--20 atom-count bin to 85.0\% in the 81--100 atom-count bin, whereas it falls below 10\% for the other generative models above 20 atoms. Even in the 81--100 atom-count bin, \mgtwo generates a higher fraction of symmetric structures than most other generative models in the 1--20 atom-count bin\footnote{We determine symmetry on the generated structures before relaxation, since relaxation may increase symmetry. \gls{SUN} rates are computed on the \gls{DFT}-relaxed structures.}. The increase in \mgtwo's \gls{SUN} rate with structure size may also partly be because \dtworef contains fewer structures with many atoms (\cref{fig:unconditional_generation}(c)), which makes stable large structures more likely to be novel. Structures from \mgtwo on average have lower \gls{DFT} energies above the hull than those from either \mgone model (\cref{fig:unconditional_generation}(e)).
Training on the larger \dtwo dataset is not enough for \mgone to match the performance of \mgtwo above 20 atoms (\cref{fig:unconditional_generation}(b)). This gap suggests that \mgtwo's transformer is better suited to generating large symmetric structures than \mgone's graph neural network (\cref{tab:training-ablations}(b)).

Nevertheless, some baselines achieve higher \gls{SUN} rates than \mgtwo. For structures with up to 20 atoms, both \mgone models trained on \done (11.0\%) and \dtwo (15.5\%) outperform \mgtwo (10.5\%), possibly because \mgone was originally designed for this regime. Chemeleon2 even reaches 50.1\%, since it was optimized for the \gls{SUN} rate via reinforcement learning \cite{park2026guiding}. Above 20 atoms, GPT-6.2 Astra achieves the highest \gls{SUN} rates of all models (35.7--49.2\%), and all of its generated structures are symmetric by construction, with atoms placed on the Wyckoff positions of a chosen space group. However, most \gls{SUN} structures of Chemeleon2 and GPT-6.2 Astra have five or more elements, and many of them alloy known structures from smaller chemical systems by adding chemically similar elements on the same sites (\cref{fig:num_elements_sun}). In contrast, \mgtwo closely reproduces the distribution of the number of elements in \dtwo (\cref{fig:unconditional_generation}(d)). Under the stricter \sunx metric, the rate of Chemeleon2 in the 1--20 atom-count bin collapses to 1.6\% and that of GPT-6.2 Astra to at most 10.5\%, whereas \mgtwo retains 18.0--21.1\% above 20 atoms, the highest of all models. 
To further highlight this, we note that a model-free \emph{look-alike shuffle} baseline which randomly substitutes chemically similar elements in known structures without proposing new frameworks reaches a (ML) \gls{SUN} rate of close to 30\% but a \sunx rate of almost zero in the 1--20 atoms bin (\cref{fig:sun_gaming}(b)).
Whether compositional variants of known structures are desirable may depend on the application, highlighting the difficulty of defining general evaluation metrics \cite{leeman2024challenges} (\cref{sec:discussion}).

In summary, \mgtwo is the only generative model that generates \gls{SUN} structures at rates above 20\% for 21--100 atoms while retaining high symmetry, and it achieves the highest \sunx rate of all models in this regime (examples in \cref{fig:unconditional_generation}(f)). Next, we steer \mgtwo towards structures with novel prototypes.

\section{Generating novel structure prototypes} \label{sec:prototypes}

A common strategy for expanding the search space of materials is to substitute elements in known crystal structures or prototypes \cite{zagorac2019recent, mehl2017aflow}, resulting in a large number of candidate materials that can be screened for desirable properties. Each novel prototype therefore opens up many new candidate materials. Generative models could propose such prototypes directly, but current models mostly reproduce known prototypes or find novel ones in low-symmetry crystals \cite{negishi2026substitution}.

\begin{figure}[htb!]
    \centering
    \includegraphics[width=16cm]{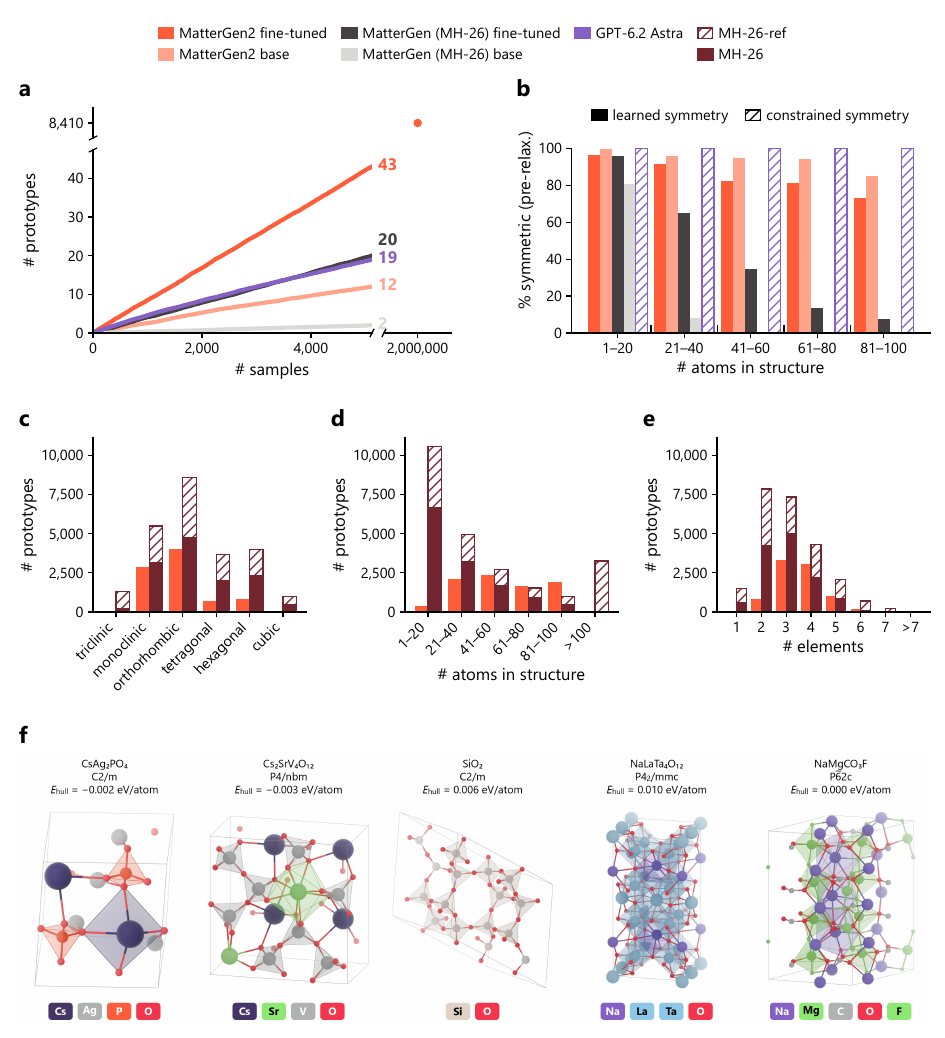}
    \caption{\textbf{Generating novel crystal structure prototypes.}
    \textbf{(a)} Number of \sunx prototypes found by the base and fine-tuned \mgtwo and \mgone (\dtwo) models and by GPT-6.2 Astra as a function of the number of samples; the numbers at the right of the curves give the counts after 5,120 samples. The top-right marker shows fine-tuned \mgtwo after two million samples.
    \textbf{(b)} Percentage of non-triclinic structures generated by the five models in (a), binned by number of atoms in the structures. Hatched bars mark GPT-6.2 Astra, whose symmetry is constrained by construction (atoms placed on the Wyckoff positions of a chosen space group); solid bars mark symmetry learned by the models.
    \textbf{(c)} Number of \sunx prototypes found by the fine-tuned \mgtwo model as a function of crystal family, compared with the unique structure prototypes found in \dtworef (dark red, hatched) and in \dtwo (dark red, solid).
    \textbf{(d)} Distribution of prototypes reported in (c) as a function of number of atoms in the structures (binned).
    \textbf{(e)} Distribution of prototypes reported in (c) as a function of number of elements in the structures.
    \textbf{(f)} One cherry-picked \sunx prototype found by fine-tuned \mgtwo per atom-count bin, along with its reduced formula, space group, and \gls{DFT} energy above the hull.
    }
    \label{fig:prototype_task}
\end{figure}

Here, we show that \mgtwo generates stable structures with unique, novel prototypes in symmetric crystals, which we call \emph{\sunx prototypes}. We define stability as in \cref{sec:unconditional}, and identify prototypes by their species-agnostic space group and Wyckoff positions. In addition to requiring that all prototype candidates are \sunx structures, we take two further steps. First, to guard against spurious prototypes, we require that (i) the structure is dynamically stable (\cref{app:prototype-search}), (ii) its prototype label is consistent across a range of symmetry tolerances, and (iii) its atoms are not all on the general Wyckoff position (the position without site symmetry) of a non-centrosymmetric space group, a label that any arrangement of atoms symmetrized into that group yields. Second, to increase our confidence that a prototype is novel, we require that (iv) it is not a gas phase and contains no isolated guest atoms, and (v) it does not match a known structure when element identities are ignored, even with up to two vacant or extra sites. This last check removes structures that stem from element substitutions, point-defect variants, and decorations, i.e., orderings of several elements over the sites, of known structures.

To steer \mgtwo towards novel prototypes, we fine-tune it on \dtwo, sampling each of its prototypes equally often. We first compare the base and fine-tuned versions of \mgtwo and \mgone (\dtwo) with GPT-6.2 Astra, which we prompt with the criteria above. Each model generates up to 5,120 structures (1,024 per atom-count bin), and we evaluate all of them with the same pipeline (\cref{app:prototype-search}). While fine-tuning increases the number of \sunx prototypes found by both \mgtwo and \mgone (\dtwo), \mgtwo finds more at every sampling budget, both before and after fine-tuning (\cref{fig:prototype_task}(a)). After 5,120 samples, fine-tuned \mgtwo has found 43 \sunx prototypes, compared with 20 for fine-tuned \mgone (\dtwo). As in \cref{sec:unconditional}, we attribute the difference between the models to \mgtwo's ability to generate symmetric structures with more than 20 atoms: both \mgtwo models generate mostly symmetric structures in every atom-count bin, whereas the fraction of symmetric structures generated by both \mgone (\dtwo) models drops sharply above 20 atoms (\cref{fig:prototype_task}(b)). GPT-6.2 Astra generates only symmetric structures (\cref{fig:prototype_task}(b)) and finds 19 \sunx prototypes, 17 of them with more than 20 atoms, about as many as fine-tuned \mgone (\dtwo; \cref{fig:prototype_task}(a)).

To show that the number of \sunx prototypes found by fine-tuned \mgtwo continues to increase beyond 5,120 samples, we raise its sampling budget to two million structures. While sampling this many structures is feasible thanks to \mgtwo's fast sampling (\cref{sec:overview}), running \gls{DFT} and phonon calculations on every sample is impractical. We therefore screen them through a funnel of successively more accurate and more expensive filters, from relaxations with MatterSim \cite{yang2024mattersim} to \gls{DFT} (\cref{tab:prototype-funnel}). Of the candidates that make it to \gls{DFT}, 14,313 are dynamically stable \sunx{} structures that satisfy our extended checks. They belong to 8,410 \sunx prototypes (\cref{fig:prototype_task}(a), top-right marker). Most of them have more than 20 atoms, where fewer prototypes are known: for 81--100 atoms, \mgtwo finds almost twice as many \sunx prototypes as \dtworef contains (1,891 vs.~975) (\cref{fig:prototype_task}(d)). Most \sunx prototypes are orthorhombic or monoclinic and contain three or four elements (\cref{fig:prototype_task}(c, e)), and \cref{fig:prototype_task}(f) shows examples. In summary, \mgtwo proposes novel prototypes at scale, mostly in structures with more than 20 atoms, where other generative models propose few symmetric structures.

\section{Generating high-$\kappa$ dielectrics} \label{sec:multi-prop}

Microelectronic devices require high-$\kappa$ dielectrics, i.e., materials with a wide band gap~$E_g$ and a high total dielectric constant~$\kappa_{\mathrm{tot}}$. The total dielectric constant measures how strongly a material polarizes in an electric field and is the sum of an electronic and an ionic contribution, $\kappa_{\mathrm{tot}} = \kappa_{\mathrm{el}} + \kappa_{\mathrm{ion}}$. Achieving both properties is challenging because the electronic contribution generally decreases as the band gap widens. Nevertheless, a material can meet both objectives if the ionic contribution is sufficiently large~\cite{yim2015, takigawa2026physics}. Previous searches for such materials have used first-principles screening~\cite{yim2015, petousis2017}, machine-learning-guided screening~\cite{gopakumar2022, riebesell2024}, and crystal structure prediction~\cite{qu2020}. Reinforcement learning can also steer generative models towards design objectives~\cite{black2023training, cao2025reinforcement}. For example, \citet{chen2025accelerating} used it to search for materials that combine both properties. Inspired by their MatInvent benchmark, we seek materials with a band gap $E_g \geq 3$~eV, a total dielectric constant $\kappa_{\mathrm{tot}} \geq 30$, and a figure of merit $\mathrm{FOM} = E_g\,\kappa_{\mathrm{tot}} \geq 210$~eV. Since a large ionic contribution~$\kappa_{\mathrm{ion}}$ often arises from soft polar phonons, which can also signal that a structure is dynamically unstable, we discard candidates with imaginary phonon frequencies (below $-0.1$~THz).

\begin{figure}[htb!]
    \centering
    \includegraphics[width=16cm]{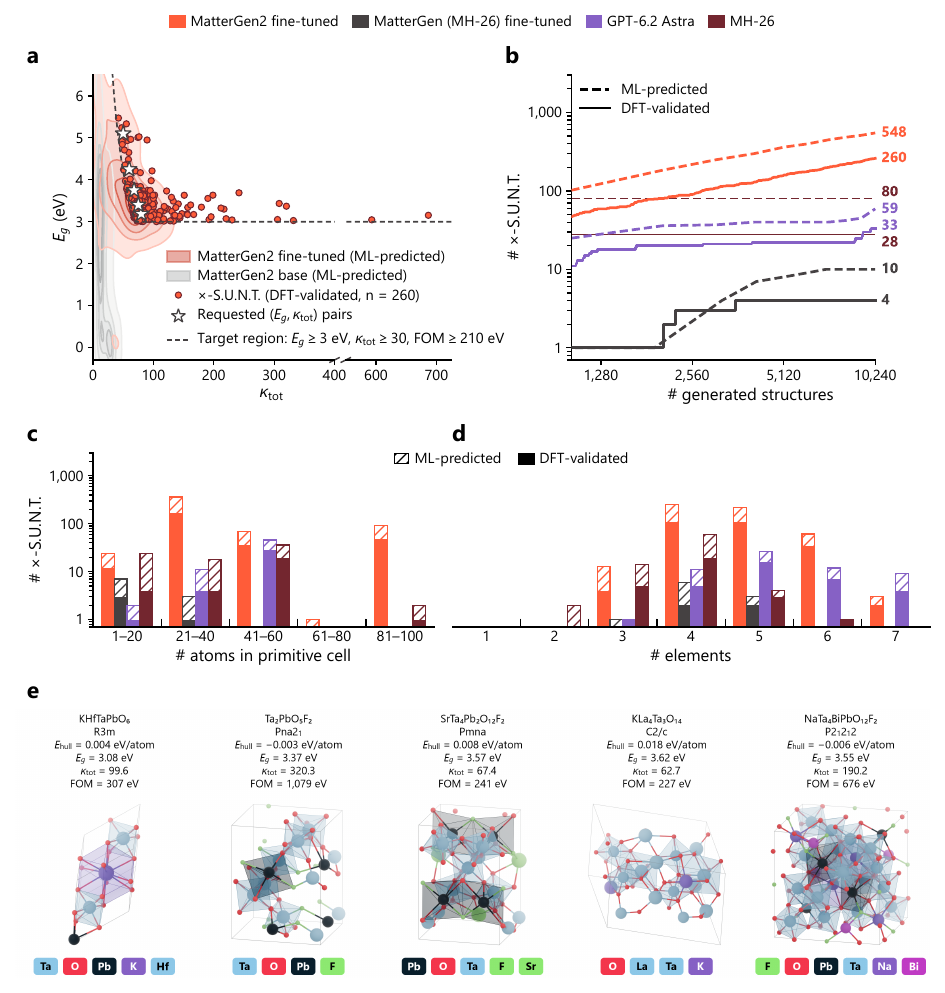}
    \caption{\textbf{Generating novel crystal structures for high-$\kappa$ dielectrics.}
    \textbf{(a)} Predicted band gap and total dielectric constant of the structures generated by \mgtwo before (base) and after (fine-tuned) 200 iterations of fine-tuning. Contours enclose 20, 40, 60, 80, and 95\% of the structures of each model. Stars mark the five requested $(E_g, \kappa_{\mathrm{tot}})$ pairs, the dashed line bounds the target region, and circles show the \gls{DFT} properties of the 260 \sunxt structures of \mgtwo in (b).
    \textbf{(b)} Number of \sunxt structures according to the property predictors (dashed) and \gls{DFT} (solid) as a function of the number of structures generated by fine-tuned \mgone (\dtwo), fine-tuned \mgtwo, and GPT-6.2 Astra, on logarithmic axes starting from the first batch of 1,024 structures. \gls{DFT} calculations are run on the \sunxt structures according to the property predictors. The thin dark red lines mark the 80 and 28 charge-balanced \dtwo structures whose predicted (dashed) and \gls{DFT} (solid) properties meet the property thresholds.
    \textbf{(c, d)} Number of \sunxt structures of (b) by (c) number of atoms in the primitive cell and (d) number of elements, according to the property predictors (hatched) and \gls{DFT} (solid), and likewise for the \dtwo structures of (b). Structures with more than seven elements are discarded during screening (\cref{app:iterative-finetuning}).
    \textbf{(e)} Cherry-picked \gls{DFT}-validated \sunxt structures of \mgtwo from (b), one each with 1--20, 21--40, and 81--100 atoms and two with 41--60 atoms. Each is shown with its space group, \gls{DFT} energy above the hull, band gap, total dielectric constant, and figure of merit.
    }
    \label{fig:high_K_dielectrics}
\end{figure}

To find materials that meet these targets, we condition \mgtwo on five pairs of band gap and total dielectric constant values, ranging from $E_g = 3.1875$~eV and $\kappa_{\mathrm{tot}} = 80$ to $E_g = 5.1$~eV and $\kappa_{\mathrm{tot}} = 50$. All pairs have the same figure of merit of $255$~eV. We then use iterative fine-tuning to steer \mgtwo towards the target region. In each of 200 iterations, we generate 1,024 structures and screen them using MatterSim and property predictors that we train for both properties (\cref{app:property-predictors}). Candidates must be \gls{SUN} and dynamically stable according to MatterSim, and their predicted properties must lie in the target region. Only candidates that pass all filters are added to the fine-tuning data. In each model update, 90\% of the training examples come from these candidates and from training structures in the target region, and 10\% come from the original training data. See \cref{app:iterative-finetuning} for the sampling targets, screening criteria, and training procedure.

We compare \mgtwo with two baselines (\cref{app:high-k-baselines}): \mgone (\dtwo) fine-tuned non-iteratively, as in \citet{zeni2025generative}, and GPT-6.2 Astra, which designs structures with its own code in batches of 1,024 and receives the screening results after each batch. We evaluate 10,240 structures (ten batches of 1,024) from each model. For \mgtwo, these are generated by the model after its last fine-tuning iteration. We keep only \sunx structures that are dynamically stable and lie in the target region ($E_g \geq 3$~eV, $\kappa_{\mathrm{tot}} \geq 30$, $E_g\,\kappa_{\mathrm{tot}} \geq 210$~eV). We call these \sunxt (\sunx on target) structures. For this evaluation, we also require that some combination of common oxidation states balances the charge (\cref{app:iterative-finetuning}).

Iterative fine-tuning of \mgtwo substantially shifts the predicted properties of its generated structures towards the requested targets (\cref{fig:high_K_dielectrics}(a)). By contrast, the base model mostly generates structures with a low predicted $\kappa_{\mathrm{tot}}$. \mgtwo also finds far more candidates than the baselines, both when evaluated with \gls{DFT} and with the property predictors (\cref{fig:high_K_dielectrics}(b)). Of its 10,240 structures, 260 are \sunxt structures according to \gls{DFT}, compared with 33 for GPT-6.2 Astra and 4 for fine-tuned \mgone (\dtwo). For comparison, we screened \dtwo with our property predictors and identified 80 charge-balanced candidates. Of these, 28 met the targets in \gls{DFT} calculations. \mgtwo finds the most predicted \sunxt structures in every atom-count bin and for every number of elements except seven, and it is the only model with candidates with 60 or more atoms (\cref{fig:high_K_dielectrics}(c, d)). At seven elements, GPT-6.2 Astra leads, in line with its tendency to generate structures with many elements (\cref{sec:unconditional}). Some candidates far exceed the targets: \ce{Ta2PbO5F2} ($\mathrm{Pna2_1}$) has a band gap of 3.37~eV and $\kappa_{\mathrm{tot}} = 320$, resulting in a figure of merit of 1,079~eV; it is shown in \cref{fig:high_K_dielectrics}(e) together with other \sunxt structures of \mgtwo. Together, these results show that \mgtwo can find many candidates that meet competing property targets, even where known materials are scarce.

\section{Discussion} \label{sec:discussion}

We introduced \mgtwo, a diffusion model that generates stable, symmetric structures with up to 100 atoms. This vastly expands the  materials space accessible by the model. A more expressive architecture, an improved sampler, and 3.8 times as much training data allow most of its generated structures to remain symmetric even at 100 atoms. To our knowledge, this is the first demonstration of this behavior for bulk inorganic crystals generated without explicit space-group constraints. Even under our stricter evaluation criteria, which reduce overcounting of compositional variants of known structures as novel, \mgtwo achieves the highest \sunx rates of all models above 20 atoms. \mgtwo proposes more than 8,000 novel structure prototypes, most of them with more than 20 atoms, and each of them can serve as a template for element substitution. Iterative fine-tuning further steers \mgtwo towards materials that satisfy multiple property constraints at once, such as high-$\kappa$ dielectrics. Because \mgtwo generates structures almost 70 times faster than \mgone, both million-scale searches and iterative fine-tuning across hundreds of rounds become computationally practical.

Despite these advances, our work has several limitations. First, we only assess synthesizability through computational proxies, including non-triclinic symmetry, a low energy above the hull, and dynamical stability (\cref{sec:unconditional,sec:prototypes,sec:multi-prop}). Improving these computational proxies is an important area of research, yet confirming that the generated structures can be synthesized ultimately requires experiments. Second, defining when a generated structure is novel remains an open challenge. Substituting chemically similar elements or changing their ratios can tune the properties of a known material \cite{leeman2024challenges}, but such compositional variants are trivial to generate (\cref{app:novelty-uniqueness}). Carefully designing novelty metrics is therefore crucial to prevent models from exploiting these metrics in unintended ways. Our stricter structure matcher and the \sunx metric account for this by matching compositional variants within and across chemical systems (\cref{sec:unconditional}). Our matcher also treats ordered approximations of the same disordered structure as identical. However, its rules for which elements can substitute for each other are heuristic. They may merge structures whose differences matter, such as different arrangements of magnetic ions. Continuous novelty metrics offer an alternative by measuring how much a structure differs from known ones \cite{hagemann2026continuous, negishi2026continuous}. Furthermore, \mgtwo generates only ordered structures, whereas many known crystals are compositionally disordered \cite{leeman2024challenges}. Finally, our results for GPT-6.2 Astra depend on the prompts, tools, and computational budgets used in this study. We did not test how alternative workflows would affect its performance.

Future work could extend \mgtwo in several directions. First, \mgtwo is not fundamentally limited to 100 atoms per unit cell. While we chose this cutoff for training and evaluation, we have not tested larger cells. Since \mgtwo generates mostly symmetric structures up to 100 atoms (\cref{fig:unconditional_generation}(b)), we expect the main obstacle for larger cells to be the cost of obtaining first-principles data for them. Beyond larger unit cells, generating fractional site occupancies directly would enable the model to design disordered materials \cite{wu2026dmflow}. In our size ablations, stability and symmetry improve with model size, but novelty declines and the overall \sunx (ML) rate peaks at an intermediate size (\cref{fig:parameter-components,tab:training-ablations}). Overfitting to the available training data could explain both the decline in novelty and \mgtwo's weaker performance on small cells (\cref{fig:unconditional_generation}(a)). More training data or a mixture-of-experts model that allocates capacity by cell size could help preserve novelty. More flexible conditioning, for example on text descriptions \cite{park2025exploration, yang2024generative}, would allow design targets that are hard to express as numerical properties. Finally, including finite-temperature effects and avoiding inconsistencies from selective Hubbard~U corrections \cite{warford2026better} would make our assessment of synthesizability more reliable.

\section*{Use of AI tools}
We used GitHub Copilot to help edit the text, write analysis and model code, and orchestrate some of the figures. The authors take full responsibility for the content of this paper.

\printbibliography

\clearpage
\appendix
\renewcommand*{\theHsection}{\Alph{section}}
\startcontents[si]
\pdfbookmark[0]{Supplementary Information}{si-contents}
{\TitleFont Supplementary Information\par}
\section*{Table of Contents}
\begingroup
\hypersetup{linkcolor=black,linktoc=all}
\printcontents[si]{si}{1}[2]{}
\endgroup
\clearpage

\section{Model details} \label{app:model}

Here we describe the unconditional base model. \mgtwo retains the joint diffusion framework of \mgone \cite{zeni2025generative}, while changing the denoising architecture, the dependence of geometric corruption on structure size, and the reverse sampling process. We refer to \mgone for background on diffusion over periodic structures and describe the components needed to specify \mgtwo below.

\subsection{Representation and denoising architecture} \label{app:model-architecture}

We use bold symbols for vectors and matrices. A structure with $N$ atoms is represented by $\mathcal{M}=(\bm{A},\bm{F},\bm{L})$, where $\bm{A}=(a_1,\ldots,a_N)$ contains the element identities, $\bm{F}=(\bm{f}_1,\ldots,\bm{f}_N)^\mathsf{T}\in[0,1)^{N\times3}$ contains the fractional coordinates, and $\bm{L}\in\mathbb{R}^{3\times3}$ is the lattice matrix. The number of atoms is fixed throughout a diffusion trajectory. As in \mgone, we remove the global Cartesian rotation of the clean lattice by polar decomposition and perform diffusion in the space of symmetric lattice matrices.

\begin{figure}[tp]
    \centering
    \includegraphics[width=\linewidth]{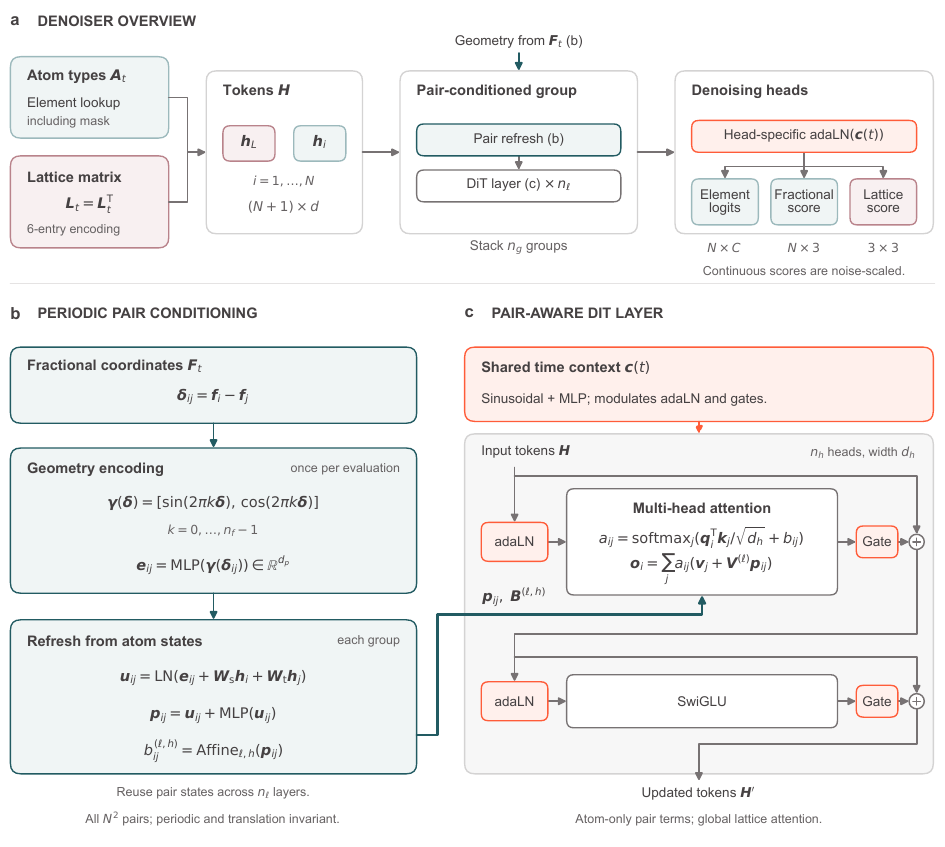}
    \caption{
    \textbf{\mgtwo denoising architecture.}
    \textbf{(a)} Noisy element identities $\bm{A}_t$, including a mask type, and the six independent entries of the symmetric lattice representation $\bm{L}_t$ form $N$ atom tokens and one lattice token. The width-$d$ sequence passes through $n_g$ groups of $n_\ell$ \gls{DiT} layers. Three separately modulated heads produce element logits and denoising predictions for the fractional coordinates and lattice.
    \textbf{(b)} Integer-frequency Fourier features of fractional displacements $\bm{\delta}_{ij}=\bm{f}_i-\bm{f}_j$ provide periodic, translation-invariant geometry inputs \cite{jiao2023crystal}. All within-cell atom pairs are processed without a real-space cutoff or explicit cell replication. Geometry embeddings $\bm{e}_{ij}$ are computed once per denoiser evaluation; pair features are refreshed from the current atom states at each group boundary and reused across its $n_\ell$ layers.
    \textbf{(c)} Shared time context $\bm{c}(t)$ modulates adaptive layer normalization (adaLN-Zero) and the residual gates \cite{peebles2023scalable}. The attention equations show one head, with layer/head indices omitted except on the projection $\bm{V}^{(\ell)}$, which is shared across heads. Head outputs are concatenated and projected before gating. Pair terms are zero whenever either token is the lattice token (index zero), which otherwise attends globally. LN denotes layer normalization, MLP a multilayer perceptron, and SwiGLU the gated feed-forward block. \Cref{tab:model_architecture} defines the dimensions and base-model settings.
    }
    \label{fig:model_architecture}
\end{figure}

The \mgone denoiser uses four GemNet-dT message-passing layers, node and edge representations of width 512, and a periodic neighbor graph with a cutoff of 7~\AA{} \cite{gasteiger2021gemnet,zeni2025generative}. We instead use a \gls{DiT} \cite{peebles2023scalable} with global, pair-conditioned attention, shown in \cref{fig:model_architecture}. Each noisy element identity, including an additional absorbing mask type, is embedded as an atom token. A separate lattice token encodes the six independent entries of the noisy symmetric lattice. These $N+1$ tokens have width $d$; the lattice token occupies index zero. A sinusoidal embedding of the diffusion time provides a shared conditioning vector, which each transformer layer maps to its own adaptive layer normalization and residual gates.

\begin{table}[htbp]
    \centering
    \caption{\textbf{Architecture notation and base-model settings.}
    Symbols used in \cref{fig:model_architecture}, with values for the base model. The per-head width and total depth are derived from the other settings.}
    \label{tab:model_architecture}
    \small
    \begin{tabular}{@{}llr@{}}
        \toprule
        Quantity & Symbol & Base model \\
        \midrule
        Token width & $d$ & 1,024 \\
        Pair-feature width & $d_p$ & 128 \\
        Attention heads per layer & $n_h$ & 8 \\
        Per-head width & $d_h=d/n_h$ & 128 \\
        Pair-conditioning groups & $n_g$ & 4 \\
        \acrshort{DiT} layers per group & $n_\ell$ & 6 \\
        Total \acrshort{DiT} layers & $n_g n_\ell$ & 24 \\
        Fourier harmonics per coordinate & $n_f$ & 32 \\
        Element-logit classes (including mask) & $C$ & 101 \\
        \bottomrule
    \end{tabular}
\end{table}

\paragraph{Periodic pair features.}
Following DiffCSP \cite{jiao2023crystal}, we encode fractional displacements $\bm{\delta}_{ij}=\bm{f}_i-\bm{f}_j$ coordinate-wise as
\begin{equation}
    \bm{\gamma}(\bm{\delta}_{ij})=
    \bigoplus_{r=1}^{3}
    \left[\sin(2\pi k\delta_{ij,r}),\cos(2\pi k\delta_{ij,r})\right]_{k=0}^{n_f-1},
    \label{eq:mg2-fourier}
\end{equation}
where $\bigoplus$ denotes concatenation. Integer frequencies make this encoding periodic, so computing displacements modulo one leaves the features unchanged. Using relative rather than absolute coordinates also makes the geometric input invariant to a common translation of all atoms, including translations across periodic boundaries. We compute features for all ordered atom pairs within the unit cell, without a real-space cutoff or explicit replication of neighboring cells.

A geometry \gls{MLP} maps $\bm{\gamma}(\bm{\delta}_{ij})$ to an embedding $\bm{e}_{ij}\in\mathbb{R}^{d_p}$ once per denoiser evaluation. The transformer layers are divided into $n_g$ groups of $n_\ell$ layers. At the start of group $g$, the current atom states $\bm{h}_i^{(g)}$ and $\bm{h}_j^{(g)}$ are combined with the geometry embedding:
\begin{equation}
    \begin{aligned}
        \bm{u}_{ij}^{(g)} &=
        \operatorname{LN}\!\left(\bm{e}_{ij}+\bm{W}_{\mathrm{s}}^{(g)}\bm{h}_i^{(g)}
        +\bm{W}_{\mathrm{t}}^{(g)}\bm{h}_j^{(g)}\right),\\
        \bm{p}_{ij}^{(g)} &= \bm{u}_{ij}^{(g)}
        +\operatorname{MLP}_{\mathrm{pair}}^{(g)}\!\left(\bm{u}_{ij}^{(g)}\right).
    \end{aligned}
    \label{eq:mg2-pair-update}
\end{equation}
The resulting pair features are reused across the layers in that group. Thus, the geometry encoding is shared throughout a denoiser evaluation, while its combination with the evolving atom representations is refreshed at each group boundary.

\paragraph{Pair-conditioned attention and output heads.}
For layer $\ell$ and attention head $h$, pair features contribute both an additive attention bias and an additional value:
\begin{equation}
    \begin{aligned}
        a_{ij}^{(\ell,h)}
        &=\operatorname{softmax}_{j}\!\left(
        \frac{(\bm{q}_i^{(\ell,h)})^\mathsf{T}\bm{k}_j^{(\ell,h)}}{\sqrt{d_h}}
        +b_{ij}^{(\ell,h)}\right),\\
        \bm{o}_i^{(\ell,h)}
        &=\sum_{j=0}^{N}a_{ij}^{(\ell,h)}
        \left(\bm{v}_j^{(\ell,h)}+\bm{V}^{(\ell)}\bm{p}_{ij}^{(g)}\right).
    \end{aligned}
    \label{eq:mg2-attention}
\end{equation}
Here $\bm{q}_i$, $\bm{k}_j$, and $\bm{v}_j$ are the usual query, key, and value projections, and $b_{ij}^{(\ell,h)}$ is a layer- and head-specific affine projection of $\bm{p}_{ij}^{(g)}$. The pair-value projection $\bm{V}^{(\ell)}$ is specific to the layer but shared across its heads. Pair biases and pair-value contributions are zero for interactions involving the lattice token; the lattice token otherwise participates in the same global attention. Attention outputs are concatenated across heads and projected back to width $d$.

Each layer uses adaLN-Zero conditioning \cite{peebles2023scalable} and a SwiGLU feed-forward network \cite{shazeer2020glu} with hidden width $\lfloor 8d/3\rfloor$. Separate final adaptive-normalization modulations feed three linear output heads: element logits and fractional-coordinate predictions from the atom tokens, and six lattice components from the lattice token. The latter are assembled into a symmetric matrix. The continuous heads predict scores multiplied by the corresponding marginal noise standard deviation; these outputs are converted back to scores before sampling. The architecture is equivariant to permutations of the atoms. The base-model dimensions are given in \cref{tab:model_architecture}, and the unconditional model has approximately 465.5 million trainable parameters.

\subsection{Forward diffusion and training objective} \label{app:model-diffusion}

We draw one noise level $t$ uniformly from $[10^{-5},1)$ per training structure. Conditional on $t$, we corrupt the three fields independently:
\begin{equation}
    q(\bm{A}_t,\bm{F}_t,\bm{L}_t\mid\mathcal{M}_0)
    =q(\bm{A}_t\mid\bm{A}_0)\,q(\bm{F}_t\mid\bm{F}_0)\,q(\bm{L}_t\mid\bm{L}_0).
    \label{eq:mg2-forward-factorization}
\end{equation}
Their reverse dynamics are nevertheless coupled because all three denoiser outputs depend on the complete noisy structure $\mathcal{M}_t$.

\paragraph{Fractional coordinates.}
We retain wrapped variance-exploding diffusion,
\begin{equation}
    \bm{F}_t=\left(\bm{F}_0+\sigma_F(t)\bm{Z}_F\right)\bmod 1,
    \qquad
    \sigma_F(t)=\sigma_{\min}
    \left(\frac{\sigma_{\max}}{\sigma_{\min}}\right)^t,
    \label{eq:mg2-coordinate-corruption}
\end{equation}
where $\bm{Z}_F$ has independent standard Gaussian entries, $\sigma_{\min}=0.01$, and $\sigma_{\max}=0.6$. Unlike \mgone, which divides the fractional-coordinate noise standard deviation by $N^{1/3}$ to account for atomic density, we use the same noise schedule for every structure size. The prior used to initialize sampling is $(\sigma_{\max}\bm{Z}_F)\bmod 1$, which is approximately uniform on the periodic unit cube.

\paragraph{Lattice.}
We retain variance-preserving diffusion with symmetric noise, but replace the atom-count-dependent limiting mean and variance of \mgone by fixed values. The one-shot corruption is
\begin{equation}
    \bm{L}_t=\alpha(t)\bm{L}_0+[1-\alpha(t)]\mu_L\bm{I}
    +\sqrt{v_L[1-\alpha(t)^2]}\,\bm{Z}_{\mathrm{sym}},
    \label{eq:mg2-lattice-corruption}
\end{equation}
where $\bm{Z}_{\mathrm{sym}}$ is symmetric and its entries on and above the diagonal are independent standard Gaussians. We use $\mu_L=7~\mathrm{\AA}$, $v_L=1.5~\mathrm{\AA}^2$, and
\begin{equation}
    \alpha(t)=\exp\!\left[-\frac{1}{2}\int_0^t\beta(u)\,\mathrm{d}u\right],
    \qquad
    \beta(t)=0.1+19.9t.
    \label{eq:mg2-lattice-schedule}
\end{equation}
Sampling is initialized from $\mu_L\bm{I}+\sqrt{v_L}\bm{Z}_{\mathrm{sym}}$. In \mgone, the prior mean scales as $N^{1/3}$ and its variance as $N^{2/3}$; both are independent of $N$ here. The noisy lattice remains symmetric, but is not constrained to be positive definite throughout the trajectory.

\paragraph{Element identities.}
Let $m$ denote an absorbing mask state and let $\delta_a$ denote a point mass at element $a$. The continuous-time forward marginal for each atom is
\begin{equation}
    q(a_t\mid a_0)=(1-t)\delta_{a_0}+t\delta_m.
    \label{eq:mg2-element-corruption}
\end{equation}
The terminal prior is the all-mask state. This absorbing \gls{CTMC} \cite{campbell2022continuous} agrees with the standard absorbing \gls{D3PM} at its discrete noise levels \cite{austin2021structured}. A denoiser trained with absorbing \gls{D3PM} can therefore be used unchanged for continuous-time sampling, with a reverse time grid chosen independently of the training grid.

\paragraph{Training objective.}
We retain the weighted joint objective of \mgone,
\begin{equation}
    \mathcal{L}(\theta)
    =0.1\,\mathcal{L}_F(\theta)
    +\mathcal{L}_L(\theta)
    +\mathcal{L}_A(\theta).
    \label{eq:mg2-training-loss}
\end{equation}
The coordinate and lattice terms are variance-normalized denoising score-matching losses, using the wrapped Gaussian target for fractional coordinates. The element term is the absorbing categorical diffusion objective with an auxiliary cross-entropy loss on the clean element identities, weighted by 0.01 \cite{austin2021structured,zeni2025generative}. Atom-resolved contributions are summed within each structure. All three terms train a single network, so geometric and chemical information can be shared across the output heads.

\subsection{Training details} \label{app:model-training}

We train the unconditional model on \dtwo with Muon \cite{liu2025muon} for transformer weight matrices with at least 64 rows and 64 columns, and AdamW \cite{loshchilov2019adamw} for the remaining parameters. Both optimizers use linear learning-rate warmup followed by cosine decay (\cref{tab:mg2-training}). In contrast, \mgone used Adam with plateau-triggered learning-rate decay.

\begin{table}[htbp]
    \centering
    \caption{\textbf{Optimization settings for the unconditional base model.} Learning rates are the effective peak values after batch-size scaling.}
    \label{tab:mg2-training}
    \small
    \begin{tabularx}{\linewidth}{@{}l X@{}}
        \toprule
        Setting & Value \\
        \midrule
        Training length & 400 epochs; 601,200 scheduled updates \\
        Global batch size & $1{,}536$ (32 GPU workers, 48 structures each) \\
        Peak learning rates & Muon: $10^{-2}$; AdamW: $4.38\times10^{-4}$ \\
        Muon momentum / orthogonalization & 0.95 / five Newton--Schulz iterations \\
        AdamW parameters & $\beta_1=\beta_2=0.9$, $\epsilon=10^{-15}$ \\
        Weight decay & $10^{-4}$ for both parameter groups \\
        Gradient clipping & Element-wise clipping at 0.3 \\
        Learning-rate warmup & 60,120 updates (10\% of training), starting at 5\% of the peak \\
        Final learning rate & 5\% of the peak \\
        \bottomrule
    \end{tabularx}
\end{table}

\subsection{Reverse sampling} \label{app:model-sampling}

For each requested atom count, we initialize the element identities, fractional coordinates, and lattice from their respective priors. Atom counts are drawn separately from the distributions described in \cref{app:num-atoms-dist}. Whereas \mgone used a fixed $1{,}000$-step ancestral predictor--corrector procedure, our sampler combines continuous-time categorical updates with Euler--Maruyama predictors for the geometric fields and an additional element-type corrector. At each noise level, the first denoiser call supplies both the atom-type and geometric corrections. The second uses the corrected structure to predict all three fields at the next noise level.

For $K$ reverse steps, the default grid is $t_k=1-k/K$, $k=0,\ldots,K-1$, with an update from $t_k$ to $s_k=t_k-1/K$. The final predictor therefore reaches time zero.

\paragraph{Categorical predictor.}
Let $\pi_{\theta,i}(a\mid\mathcal{M}_t,t)$ be the predicted clean-element probabilities for atom $i$, normalized over real elements, excluding the mask state. For any $0\leq s<t\leq1$, the parallel categorical update is
\begin{equation}
    p_\theta(a_{i,s}=a\mid\mathcal{M}_t)=
    \begin{cases}
        s/t, & a_{i,t}=m,~a=m,\\
        (1-s/t)\pi_{\theta,i}(a\mid\mathcal{M}_t,t),
            & a_{i,t}=m,~a\neq m,\\
        \mathbf{1}[a=a_{i,t}], & a_{i,t}\neq m.
    \end{cases}
    \label{eq:mg2-categorical-predictor}
\end{equation}
Thus, a masked atom remains masked with probability $s/t$ and is otherwise assigned a predicted element. Already revealed elements are unchanged by this predictor. The update is defined directly for the requested interval $(s,t)$ and does not require the reverse grid to coincide with a discrete training schedule.

\paragraph{Geometric predictors.}
For a continuous field $\bm{Y}\in\{\bm{F},\bm{L}\}$, let $\bm{b}_Y(\bm{Y}_t,t)$ and $g_Y(t)$ be the drift and diffusion coefficients of the forward \gls{SDE}, and let $\bm{s}_{Y,\theta}(\mathcal{M}_t,t)$ be its predicted score. Away from the terminal coordinate update, the default Euler--Maruyama step with $\Delta t=t-s>0$ is
\begin{equation}
    \begin{aligned}
        \bm{\mu}_Y &=
        \bm{Y}_t-\left[\bm{b}_Y(\bm{Y}_t,t)
        -c_Yg_Y(t)^2\bm{s}_{Y,\theta}(\mathcal{M}_t,t)\right]\Delta t,\\
        \bm{Y}_s &=\bm{\mu}_Y+g_Y(t)\sqrt{\Delta t}\,\bm{Z}_Y.
    \end{aligned}
    \label{eq:mg2-geometric-predictor}
\end{equation}
The predictor noise multiplier is one. We use score-concentration factors $c_F=10$ and $c_L=1$. For an exact coordinate score at fixed $t$, multiplication by $c_F$ gives the score of the tempered conditional density $\widetilde p_t(\bm{F}\mid\bm{A},\bm{L})\propto p_t(\bm{F}\mid\bm{A},\bm{L})^{c_F}$. Thus, $c_F>1$ has a lower-temperature interpretation, strengthening the drift towards higher-density coordinate configurations. This score-level interpretation does not imply exact sampling from a globally tempered data distribution, since the reverse process is time-dependent and only the coordinate predictor is scaled. Related inference-time heuristics include velocity anti-annealing in FlowMM \cite{miller2024flowmm}, the exponential rotational inference schedule in FrameFlow \cite{yim2023fast}, and reduced-noise sampling in FrameDiff \cite{yim2023se3}.

Coordinate updates are wrapped modulo one, and lattice noise is symmetric. Because the coordinate corruption retains a finite minimum noise scale, we apply a final Tweedie denoising step with periodic wrapping, $(\bm{F}_t+\sigma_F(t)^2\bm{s}_{F,\theta})\bmod1$. We return the means of the final continuous updates and the modes of the final categorical updates, rather than adding a final noise draw.

\paragraph{Corrector updates.}
The parallel categorical predictor draws newly revealed element identities independently given $\mathcal{M}_t$. Their joint conditional distribution need not factorize, so parallel unmasking can introduce sampling error even with exact single-atom marginals \cite{azangulov2026parallel}. Since ordinary absorbing reverse diffusion cannot revise an identity after it has been revealed, this motivates corrector updates that revisit earlier assignments, as in discrete predictor--corrector and re-masking samplers \cite{lezama2023discrete,wang2025remasking}.

At each corrector step we independently select each unmasked atom with probability $p_{\mathrm{r}}=0.01$ and temporarily replace its identity by the mask state. We evaluate the denoiser on this partially re-masked structure and sample replacement identities for the selected atoms from its predicted distribution over real elements. Replacements are sampled independently given the re-masked configuration, giving a parallel, Gibbs-inspired correction rather than an exact block Gibbs update. This permits earlier element assignments to be reconsidered as the surrounding chemical and geometric context evolves.

ReMDM explores confidence-weighted re-masking as an optional variant \cite{wang2025remasking}, whereas PUNT uses confidence and dependency tests to choose parallel unmasking sets \cite{azangulov2026parallel}. We reuse the denoiser without training the additional corrector kernel of discrete predictor--corrector diffusion models \cite{lezama2023discrete}.

The same denoiser evaluation supplies the coordinate and lattice scores for a Langevin corrector \cite{song2021score}. For a geometric field, the unprojected update has mean $\bm{Y}_t+h_Y\bm{s}_{Y,\theta}$ and noise standard deviation $\sqrt{2h_Y}$. The step size is
\begin{equation}
    h_Y(t,s)=2r_Y^2\frac{\bar n_Y^2}{\bar g_Y^2}\,a_Y(t,s),
    \label{eq:mg2-corrector-step}
\end{equation}
where $\bar g_Y$ is the batch mean of the per-structure score norms and $\bar n_Y$ is the batch mean of $\sqrt{3N}$ for coordinates, or 3 for the lattice matrix. The variance-preserving adjustment is $a_L(t,s)=\alpha(t)^2/\alpha(s)^2$, while $a_F(t,s)=1$. We use $r_F=0.2$ and $r_L=0.4$. Fractional coordinates are wrapped after the update. For the lattice, the drifted mean is replaced by its symmetric polar factor before symmetric Gaussian noise is added.

\paragraph{Size-dependent discretization and batching.}
We allocate more reverse steps to larger structures. If $N_{\max}$ is the largest atom count in a batch, the default step budget is
\begin{equation}
    K(N_{\max})=
    \begin{cases}
        250, & 1\leq N_{\max}\leq40,\\
        500, & 40<N_{\max}\leq80,\\
        750, & 80<N_{\max}\leq100.
    \end{cases}
    \label{eq:mg2-step-budget}
\end{equation}
We group structures by step budget and sort them by atom count before batching. Each batch uses a uniform time grid.

For a batch of $B$ structures, the default resource limits are
\begin{equation}
    B\leq1{,}024,\qquad
    BN_{\max}\leq25{,}600,\qquad
    BN_{\max}^2\leq1.5\times10^6.
    \label{eq:mg2-batch-limits}
\end{equation}
These limits bound the number of structures, padded atom tokens, and padded atom pairs, respectively. Grouping similarly sized structures reduces padding overhead while accounting for both the linear-sized token activations and the quadratic-sized pair and attention tensors.

\subsection{Model ablations and sampling efficiency} \label{app:unconditional-ablations}
\begin{figure}[!htbp]
    \centering
    \includegraphics[width=16cm]{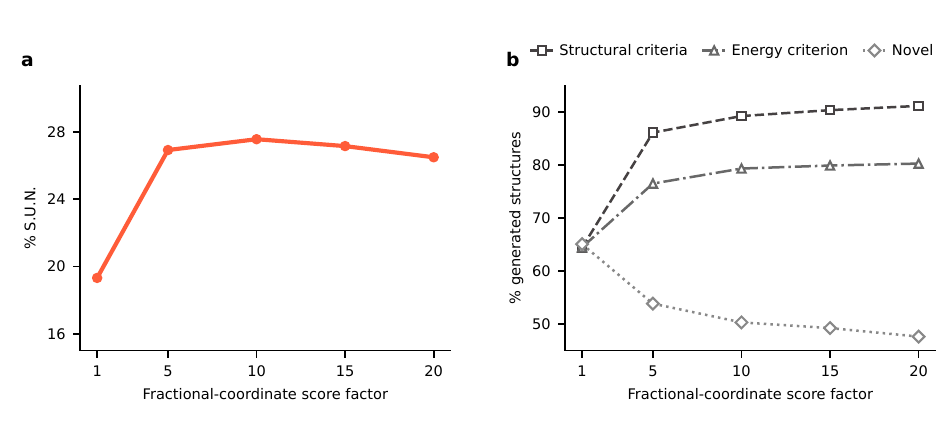}
    \caption{\textbf{Position sharpening improves structural fidelity but reduces novelty.}
    We vary the fractional-coordinate score factor $c_F$ at fixed lattice factor $c_L=1$ (\cref{eq:mg2-geometric-predictor}). Rates are means over five atom-count bins of 1,024 structures each.
    \textbf{(a)} The \gls{SUN} (ML) rate reflects this trade-off. It peaks at 27.6\% at the default $c_F=10$, compared with 19.3\% at $c_F=1$ and 26.5\% at $c_F=20$.
    \textbf{(b)} As $c_F$ increases, more structures meet the structural criteria and more meet the MatterSim energy criterion, but fewer are novel. After relaxation, 33.3\% of structures are triclinic at $c_F=1$, compared with 7.5\% at $c_F=10$ (not plotted).}
    \label{fig:ablation-score-factor}
\end{figure}

\begin{figure}[!htbp]
    \centering
    \includegraphics[width=16cm]{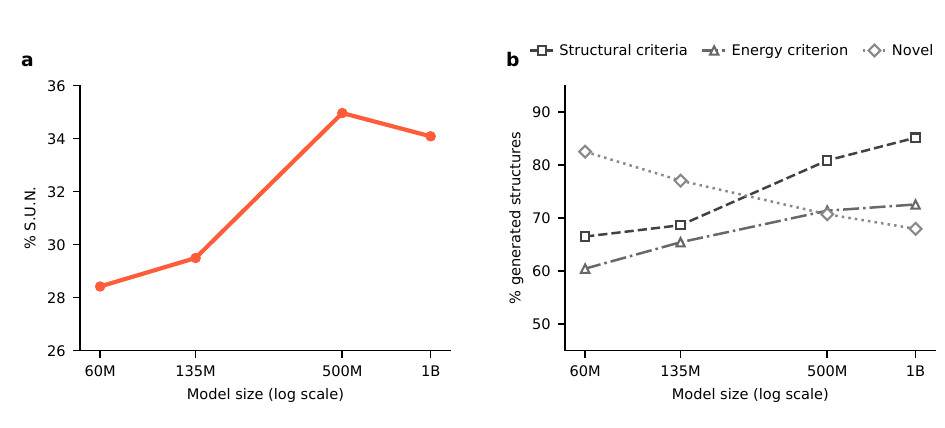}
    \caption{\textbf{Trade-off between structural fidelity and novelty across model sizes for structures with 81--100 atoms per unit cell.}
    Each model generates 1,024 structures, which we relax with MatterSim.
    \textbf{(a)} The 500M model has the highest \gls{SUN} (ML) rate.
    \textbf{(b)} Larger models generate more structures that meet the structural criteria and more that meet the MatterSim energy criterion for stability, but fewer that are novel within their chemical system. Before relaxation, the triclinic fraction falls from 27.15\% at 60M to 11.33\% at 1B (\cref{tab:training-ablations}(b)).}
    \label{fig:parameter-components}
\end{figure}

For \mgtwo, we vary the fractional-coordinate score factor (\cref{fig:ablation-score-factor}) and atom-type re-masking (\cref{tab:training-ablations}), using the same sampling budget within each atom-count bin (\cref{eq:mg2-step-budget}). Unlike the \gls{DFT} evaluation in \cref{fig:unconditional_generation}(a), these ablations use MatterSim \cite{yang2024mattersim} for relaxation and energies. We assess the structural criteria of stability on the relaxed structures (\cref{app:stability}). For the \gls{SUN} rates in \cref{fig:ablation-score-factor,fig:parameter-components}, we match structures within each chemical system. For the \sunx rates in \cref{tab:training-ablations}(a), we also match across nested chemical systems (\cref{app:novelty-uniqueness}).

\paragraph{Atom-type re-masking.}
For the 500M base model, \cref{tab:training-ablations}(a) reports overall \sunx (ML) rates of 23.24\% with re-masking and 22.09\% without it. Re-masking also lowers the overall fraction of triclinic structures before relaxation from 8.09\% to 6.48\% (\cref{tab:training-ablations}(b)).

\paragraph{Training ablations.}
For 1--20 atoms, the 60M \gls{DiT} has a higher MatterSim \sunx rate than the 500M base model (8.50\% vs.~7.23\%), whereas the 135M model has a lower rate (6.64\%; \cref{tab:training-ablations}(a)). For 81--100 atoms, the corresponding rates are 33.30\% for the base model, 28.03\% for the 135M model, and 26.07\% for the 60M model.

We use the largest atom-count bin (81--100 atoms) to illustrate the trade-off between structural fidelity and novelty (\cref{fig:parameter-components}(b)). The fractions meeting the structural criteria and the energy criterion for stability both rise with model size, while the fraction of novel structures falls from 82.5\% at 60M to 68.0\% at 1B. The \gls{SUN} (ML) rate in this bin peaks at 500M (\cref{fig:parameter-components}(a)).

The overall fraction of triclinic structures before relaxation decreases with model size (\cref{tab:training-ablations}(b)). The 1B model has a slightly lower overall \sunx rate than the 500M base model (22.38\% vs.~23.24\%; \cref{tab:training-ablations}(a)).

Computing pair features once per denoiser evaluation retains their contributions to both attention biases and values, whereas the static-bias variant omits the pair values. Both variants have lower overall \sunx rates than the 500M base model (23.24\%): 21.70\% for shared pair features and 21.29\% with static bias (\cref{tab:training-ablations}(a)). Their triclinic fractions before relaxation are 6.74\% and 8.30\%, respectively (\cref{tab:training-ablations}(b)).

We chose atom-count-independent coordinate and lattice corruptions during early experiments. In the 500M \mgtwo model, restoring both \mgone corruptions gave a slightly higher MatterSim \sunx rate (23.73\% vs.~23.24\%) and a lower fraction of triclinic structures before relaxation (4.16\% vs.~6.48\%; \cref{tab:training-ablations}).

\begin{table}[!htbp]
    \centering
    \caption{\textbf{Effect of training and sampling choices on \sunx rates and symmetry.}
    Rates use all 1,024 structures per bin (5,120 overall). $\Delta$ is the variant's overall rate minus the 500M base rate, in percentage points.
    The base row uses the $c_F=10$ samples from \cref{fig:ablation-score-factor} ($p_{\mathrm{r}}=0.01$). The last row disables only atom-type re-masking ($p_{\mathrm{r}}=0$). The corruption variants restore \mgone's atom-count dependence.
    \textbf{(a)} \sunx rates using MatterSim relaxation and energies, with matching as in \cref{app:novelty-uniqueness}.
    \textbf{(b)} Fraction of structures classified as triclinic ($\mathrm{P1}$ or $\mathrm{P\bar{1}}$) by disorder-aware symmetry analysis before relaxation.}
    \label{tab:training-ablations}
    \small
    \setlength{\tabcolsep}{2.5pt}
    \begin{tabular*}{\linewidth}{@{\extracolsep{\fill}}l*{7}{c}@{}}
        \toprule
        & \multicolumn{5}{c}{Atoms per unit cell} & & \\
        \cmidrule(lr){2-6}
        Variant & 1--20 & 21--40 & 41--60 & 61--80 & 81--100 & Overall & $\Delta$ (pp) \\
        \midrule
        \multicolumn{8}{@{}l}{\textbf{(a)} \sunx (ML, \%) $\uparrow$} \\[2pt]
        \textbf{500M \gls{DiT} (base)}     & 7.23 & 21.48 & 27.05 & 27.15 & 33.30 & 23.24 & --- \\
        60M \gls{DiT}               & 8.50 & 19.73 & 25.68 & 26.37 & 26.07 & 21.27 & $-1.97$ \\
        135M \gls{DiT}              & 6.64 & 21.29 & 26.37 & 26.56 & 28.03 & 21.78 & $-1.46$ \\
        1B \gls{DiT}                & 7.62 & 20.80 & 22.27 & 29.49 & 31.74 & 22.38 & $-0.86$ \\
        Pair features shared across all layers & 8.30 & 22.66 & 22.46 & 25.39 & 29.69 & 21.70 & $-1.54$ \\
        Static bias, no pair values  & 8.20 & 22.46 & 23.14 & 24.22 & 28.42 & 21.29 & $-1.95$ \\
        AdamW only                   & 7.13 & 23.93 & 23.44 & 27.83 & 31.84 & 22.83 & $-0.41$ \\
        \addlinespace
        \multicolumn{8}{@{}l}{\emph{Atom-count-dependent corruption}} \\
        \quad Coordinates only       & 9.77 & 23.63 & 23.44 & 25.88 & 32.91 & 23.12 & $-0.12$ \\
        \quad Lattice only           & 7.03 & 22.27 & 25.00 & 24.32 & 30.96 & 21.91 & $-1.33$ \\
        \quad Coordinates and lattice & 8.59 & 23.73 & 23.44 & 27.25 & 35.64 & 23.73 & $+0.49$ \\
        \addlinespace
        \mgone (\dtwo), $c_F=10$     & 11.33 & 7.23 & 1.66 & 0.00 & 0.10 & 4.06 & $-19.18$ \\
        \addlinespace
        \multicolumn{8}{@{}l}{\emph{Sampling change only}} \\
        No atom-type re-masking      & 7.62 & 20.70 & 23.93 & 27.73 & 30.47 & 22.09 & $-1.15$ \\
        \midrule
        \multicolumn{8}{@{}l}{\textbf{(b)} Triclinic before MatterSim relaxation (\%) $\downarrow$} \\[2pt]
        \textbf{500M \gls{DiT} (base)}     & 1.07 & 4.39 & 5.76 & 5.86 & 15.33 & 6.48 & --- \\
        60M \gls{DiT}               & 1.95 & 8.30 & 13.38 & 13.87 & 27.15 & 12.93 & $+6.45$ \\
        135M \gls{DiT}              & 1.27 & 5.86 & 11.33 & 9.86 & 25.88 & 10.84 & $+4.36$ \\
        1B \gls{DiT}                & 0.68 & 1.86 & 4.79 & 4.30 & 11.33 & 4.59 & $-1.89$ \\
        Pair features shared across all layers & 1.27 & 4.30 & 8.30 & 5.47 & 14.36 & 6.74 & $+0.25$ \\
        Static bias, no pair values  & 1.07 & 6.93 & 5.57 & 7.13 & 20.80 & 8.30 & $+1.82$ \\
        AdamW only                   & 1.07 & 4.69 & 5.86 & 5.47 & 13.48 & 6.11 & $-0.37$ \\
        \addlinespace
        \multicolumn{8}{@{}l}{\emph{Atom-count-dependent corruption}} \\
        \quad Coordinates only       & 0.98 & 2.15 & 4.88 & 2.83 &  8.11 & 3.79 & $-2.70$ \\
        \quad Lattice only           & 0.59 & 3.52 & 3.91 & 4.59 & 13.18 & 5.16 & $-1.33$ \\
        \quad Coordinates and lattice & 0.88 & 3.03 & 3.61 & 4.00 &  9.28 & 4.16 & $-2.32$ \\
        \addlinespace
        \mgone (\dtwo), $c_F=10$ & 9.67 & 78.03 & 96.29 & 100.00 & 99.80 & 76.76 & $+70.27$ \\
        \addlinespace
        \multicolumn{8}{@{}l}{\emph{Sampling change only}} \\
        No atom-type re-masking      & 1.76 & 5.08 & 8.01 & 8.98 & 16.60 & 8.09 & $+1.60$ \\
        \bottomrule
    \end{tabular*}
\end{table}

\paragraph{Sampling speed.}
\Cref{tab:sampling-speed} compares the GPU time required by the two unconditional samplers. The \mgtwo \gls{DiT} uses compiled bfloat16 inference with size-dependent step counts (\cref{eq:mg2-step-budget}) and size-aware batching (\cref{eq:mg2-batch-limits}). The \mgone sampler uses native TF32 inference with 1,000 steps and a fixed batch size of 64. Over the five equally sized bins, \mgone requires about 69 times as many GPU-minutes as \mgtwo. This comparison measures the combined effect of the model and sampling choices, not the cost of a single denoiser evaluation.

\begin{table}[!htbp]
    \centering
    \caption{\textbf{Unconditional sampling cost in GPU-minutes on NVIDIA A100 (80~GB) GPUs.}
    Timings are from separate benchmark runs with 1,024 generated structures per bin. Speedup is the ratio of \mgone to \mgtwo GPU time.}
    \label{tab:sampling-speed}
    \small
    \begin{tabular}{@{}lrrr@{}}
        \toprule
        Atoms per unit cell & \mgtwo & \mgone & Speedup \\
        \midrule
        1--20   &  1.46 &   170.66 & $117\times$ \\
        21--40  &  3.25 &   460.84 & $142\times$ \\
        41--60  &  8.16 &   645.15 &  $79\times$ \\
        61--80  & 12.16 &   894.55 &  $74\times$ \\
        81--100 & 24.35 & 1,243.58 &  $51\times$ \\
        \midrule
        Total (5,120 structures) & 49.38 & 3,414.77 &  $69\times$ \\
        \bottomrule
    \end{tabular}
\end{table}

\section{Data}

\subsection{Training and reference datasets} \label{app:train-ref-data}
\begin{figure}[h!]
    \centering
    \includegraphics[width=16cm]{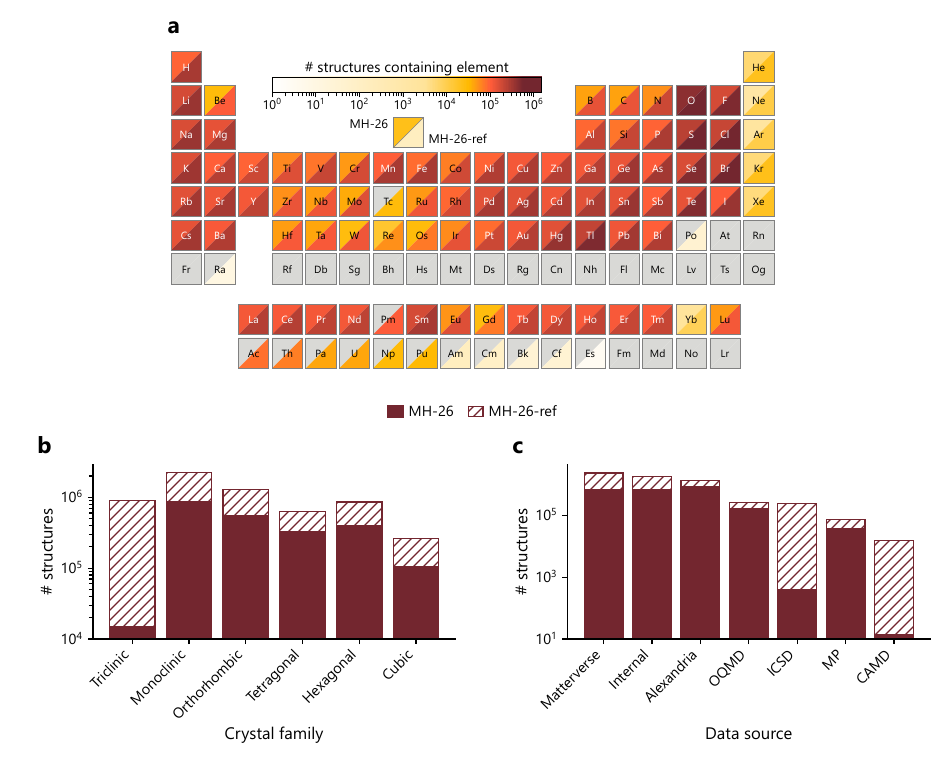}
    \caption{\textbf{Reference and training datasets.}
    \textbf{(a)} Element occurrence in \dtwo (top-left half of each tile) and \dtworef (bottom-right half).
    \textbf{(b)} Distribution of crystal families in \dtwo (solid) and \dtworef (hatched).
    \textbf{(c)} Data source for structures contained in \dtwo (solid) and \dtworef (hatched). Structures found in several data sources are counted once for each of their sources. The ordered and disordered \gls{ICSD} structures of \dtworef are counted under \gls{ICSD}.
    }
    \label{fig:dataset_stats}
\end{figure}

The reference dataset \dtworef aggregates structures fetched from the Alexandria dataset \cite{Cavignac2026Alexandria}, the \gls{MP} \cite{jain2013commentary, horton2025accelerated}, Matterverse \cite{chen2022universal}, \gls{ICSD} \cite{nist_icsd}, \gls{OQMD} \cite{saal2013materials, kirklin2015open, oqmd_psdi}, \gls{CAMD} \cite{ye2022novel}, and structures generated internally.
We relaxed the ordered structures that we computed internally with the \gls{MP}'s \texttt{DoubleRelaxAndStatic} settings in the \gls{VASP}~\cite{kresse1996vasp, kresse1999vasp}. Before \gls{DFT} relaxation, structures were symmetrized using a positional tolerance of 0.01~\AA{} and an angular tolerance of $5^\circ$, converted to primitive cells, and lattice-reduced using the Lenstra--Lenstra--Lovász algorithm. We use \gls{PAW} pseudopotentials~\cite{bloechl1994paw} compatible with the \gls{MP}, except for the 11 elements listed in \cref{tab:internal-potcars-mp-differences}. To the best of our knowledge, we only use external \gls{DFT} calculations that are consistent with these settings.
After \gls{DFT} relaxation, we de-duplicated entries via the pymatgen \cite{ong2013python, george2026pymatgen} \texttt{StructureMatcher} tool; this yielded a total of 5,916,482 ordered structures, together with their \gls{PBE} formation energy values. \dtworef further contains the 122,002 ordered and 113,150 disordered structures from \gls{ICSD} as reported, without \gls{DFT} relaxation, for a total of 6,151,634 structures.
We then computed the energy above the hull for all ordered structures containing seven or fewer elements, and adopted the TRI110 energy correction scheme to enable comparison of \gls{PBE} and \gls{PBE}+U energies, and to better align formation energies to their experimental values~\cite{rohr2024simple}.
The dataset \dtwo is obtained via the following steps starting from the 5,916,482 \gls{DFT}-relaxed ordered structures in \dtworef:
\begin{itemize}
    \item Remove structures containing radioactive elements
    \item Remove structures with more than 100 atoms in the unit cell or more than seven distinct elements
    \item Remove structures that are not experimentally verified and have an energy above the hull $>0.1$~eV/atom
    \item Remove structures that are not experimentally verified and are triclinic
    \item Remove structures that are experimentally verified but have an energy above the hull $>1$~eV/atom
    \item Remaining structures that are found only in \gls{ICSD} or \gls{CAMD} are reserved for the test set
    \item Remaining structures are randomly split 90/10 between the training and validation sets
\end{itemize}
The above procedure results in training, validation, and test splits with 2,308,010, 256,446, and 25,785 structures, respectively. \dtwo denotes the training split. The validation and test splits are held out. For the structures in \dtwo and \dtworef, \cref{fig:dataset_stats}(a) reports the occurrence of elements, \cref{fig:dataset_stats}(b) the distribution of crystal families, and \cref{fig:dataset_stats}(c) the data source. \Cref{fig:icsd-camd-rediscovery} shows how many held-out structures we recover from each source.

\begin{table}[htbp]
  \centering
  \caption{\textbf{\Gls{GGA} and \gls{GGA}+U POTCARs that differ from the \gls{MP} compatible set.} TITEL and hash of the POTCAR that we use for each of the 11 elements; all other elements use the \gls{MP} POTCARs.}
  \label{tab:internal-potcars-mp-differences}
  \small
  \renewcommand{\arraystretch}{1.2}
  \begin{tabularx}{0.7\textwidth}{@{}l X l@{}}
    \toprule
    Element & TITEL & Hash \\
    \midrule
    Ce & \texttt{PAW\_PBE Ce 23Dec2003} & \texttt{2154db208f661841506bec2c55244470} \\
    Eu & \texttt{PAW\_PBE Eu 23Dec2003} & \texttt{859fd9e4dcfab950524fa81bb600e9b4} \\
    Gd & \texttt{PAW\_PBE Gd 23Dec2003} & \texttt{eb91a2f52cea916ea6443c629e24f826} \\
    Ge & \texttt{PAW\_PBE Ge\_d 03Jul2007} & \texttt{2c8959b46c1cbc12ec2caf57fcdb4fc5} \\
    Li & \texttt{PAW\_PBE Li\_sv 10Sep2004} & \texttt{8245d7383d7556214082aa40a887cd96} \\
    Mg & \texttt{PAW\_PBE Mg\_pv 13Apr2007} & \texttt{7a73c1cd580008de85139c0c254c5bd2} \\
    Na & \texttt{PAW\_PBE Na\_pv 19Sep2006} & \texttt{d7f4f88f9bf062823644a13ca194302a} \\
    Pd & \texttt{PAW\_PBE Pd 05Jan2001} & \texttt{181ffd1b1f98629820c4a39e5ef50ce3} \\
    Sm & \texttt{PAW\_PBE Sm\_3 07Sep2000} & \texttt{2dad22c90f8ce4b0cd4d055d3b90973d} \\
    Tm & \texttt{PAW\_PBE Tm\_3 20Jan2003} & \texttt{94a07cb7949b01305cb161da0cbfb492} \\
    Yb & \texttt{PAW\_PBE Yb\_3 08Jul2013} & \texttt{15cd88d25df8bf0d6925ec5c4c08d7ec} \\
    \bottomrule
  \end{tabularx}

  \vspace{0.6em}
  \begin{minipage}{0.7\textwidth}
    \footnotesize
    \medskip
    Ce, Eu, Gd, Ge, Li, Mg, and Na have different TITEL dates.
    Pd and Sm retain the same TITEL as the \gls{MP} reference but have different
    hashes and numerical summary statistics.
    The \texttt{Yb\_3} selection agrees with \gls{MP}'s documented switch on 2023-05-02.
    See \href{https://docs.materialsproject.org/methodology/materials-methodology/calculation-details/gga+u-calculations/pseudopotentials}{Materials Project pseudopotential documentation}.
  \end{minipage}
\end{table}

\section{Metrics} \label{app:metrics}
Unless stated otherwise, all metrics are computed on the final \gls{DFT}-relaxed structures, obtained with the same workflow and settings used for the reference data (\cref{app:train-ref-data}). Rates are always normalized by the number of \emph{generated} structures: samples that are discarded before \gls{DFT}, or whose calculations fail, count as failures. Symmetry is determined with Spglib \cite{togo2024spglib} through pymatgen \cite{ong2013python, george2026pymatgen}, using a positional tolerance of 0.1~\AA{} and an angular tolerance of $5^\circ$ unless stated otherwise.

\subsection{Stability} \label{app:stability}
A structure is stable if it satisfies the three structural criteria, the energy criterion, and the \gls{PBE}/\gls{PBE}+U anion ratio criterion below. The structural criteria reduce the number of falsely identified stable structures.
\paragraph{Physical plausibility.} The shortest interatomic distance, including the distance between an atom and its own periodic images, is larger than 0.5~\AA{}; the volume per atom is larger than 1~\AA$^3$; and the smallest ratio between the distance of two atoms and the sum of their atomic radii lies between 0.5 and 1.25.
\paragraph{Non-triclinic symmetry.} The space group of the structure is neither $\mathrm{P1}$ nor $\mathrm{P\bar{1}}$. We use a disorder-aware symmetry analysis: before symmetry detection, chemically similar elements (modified Hume-Rothery criterion: relative difference in atomic radius at most 30\% and difference in Pauling electronegativity at most 1.0) \cite{zeni2025generative} are grouped and replaced by a common partially occupied species. As a result, an ordering of similar elements over a symmetric arrangement of sites, which could equally be described as a disordered alloy, is not classified as triclinic. The fractions of non-triclinic generated structures in \cref{fig:unconditional_generation}(b) and \cref{fig:prototype_task}(b) apply the same analysis to the unrelaxed generated structures.
\paragraph{Three-dimensionality.} The nearest-neighbor graph is three-dimensional according to the algorithm of \citet{larsen2019definition}, using neighbors from CrystalNN \cite{pan2021benchmarking} with purely geometric criteria (no electronegativity weighting, distance cutoffs, or porous adjustment; 7~\AA{} search radius). Because no chemical information is included, this check mainly removes structures with clearly disconnected fragments. If the analysis fails, we count the structure as not three-dimensional.
\paragraph{Energy above hull.} The \gls{DFT} energy above the convex hull is at most 0.1~eV/atom. Energies are corrected with the TRI110 scheme \cite{rohr2024simple}, and hulls are built from the \gls{DFT}-relaxed entries of \dtworef only, so that generated structures neither contribute to the hull nor compete with each other. Consistently with \cref{app:train-ref-data}, hulls are only computed for chemical systems with at most seven elements, and structures with more elements are considered unstable.
\paragraph{\gls{PBE}/\gls{PBE}+U anion ratio.} \label{app:plus-u-anion-validity}
In the TRI110 scheme, as in the \gls{MP} mixing scheme, the presence of any oxygen or fluorine atom switches a structure containing Co, Cr, Fe, Mn, Mo, Ni, V, or W to \gls{PBE}+U, and the fitted oxide correction for each of these elements is then applied to every one of their sites. This correction is fitted on oxides and fluorides, in which these elements are bonded to O or F. In mixed-anion compounds with only trace O or F (e.g., a selenide or chloride with a single O or F site), most +U sites are instead bonded to other anions, and the correction artificially lowers their energy above the hull (see also \citet{warford2026better}). A generative model can thus produce spuriously stable structures by adding a single O or F atom to an otherwise unstable structure. We therefore additionally consider a structure unstable if $r = (2 n_\mathrm{O} + n_\mathrm{F}) / n_U \le 0.5$, where $n_\mathrm{O}$, $n_\mathrm{F}$, and $n_U$ are the numbers of O, F, and +U element sites, i.e., if the O and F sites, counting each O twice, are at most half as many as the +U sites. Structures without O and F, or without +U elements, are unaffected. This changes very few results: in \cref{fig:unconditional_generation}, it removes three \gls{SUN} structures of \mgtwo and one of \mgone (\dtwo), and in the large-scale prototype search it removes 178 of the 49,809 remaining \gls{DFT} structures (\cref{tab:prototype-funnel}).

\subsection{Novelty and uniqueness} \label{app:novelty-uniqueness}
\paragraph{Disorder-aware structure matcher.} Compositional disorder is common in experimentally reported materials: an ordered structure generated by a model may simply be one realization of a known disordered structure, in which chemically similar elements share the same sites \cite{zeni2025generative, juelsholt2026challenges}. We here develop and adopt a variant of the ordered-disordered structure matcher of \mgone \cite{zeni2025generative}. As in \mgone, elements are grouped according to the modified Hume-Rothery criterion of \cref{app:stability}, each group is replaced by a common partially occupied species, and structures are compared with the pymatgen \cite{ong2013python, george2026pymatgen} \texttt{StructureMatcher} (length tolerance 0.2, site tolerance 0.3, angle tolerance $5^\circ$, volume scaling, supercell, and subset matching allowed) using the \texttt{OrderDisorderElementComparator}, so that a disordered site matches any of the species it may host.
The matcher differs from that of \mgone in two respects. First, \mgone only compared ordered structures with identical reduced formulas, and ordered with disordered structures if their element fractions differed by less than 10\%. We instead merge the elements of each group and compare two structures whenever every group of one is contained in a distinct group of the other with the same reduced group stoichiometry, regardless of the ratio between elements within a group. For example, 
\ce{Fe2Ni4O6} and \ce{FeNi5O6}, which \mgone considered distinct, are now compared. Second, \mgone first compared two ordered structures directly and disordered one of them only if no match was found, whereas we disorder both structures, after removing oxidation states, before comparing their Niggli-reduced primitive cells.
\paragraph{Novelty and uniqueness.} A structure is novel if it does not match any structure of \dtworef, including the ordered and disordered \gls{ICSD} entries, within the same chemical system. A structure is unique if it does not match any structure generated earlier by the same model within the same chemical system that meets the structural criteria of stability (\cref{app:stability}). A \gls{SUN} structure is stable, novel, and unique.

\begin{figure}[!htb]
    \centering
    \includegraphics[width=16cm]{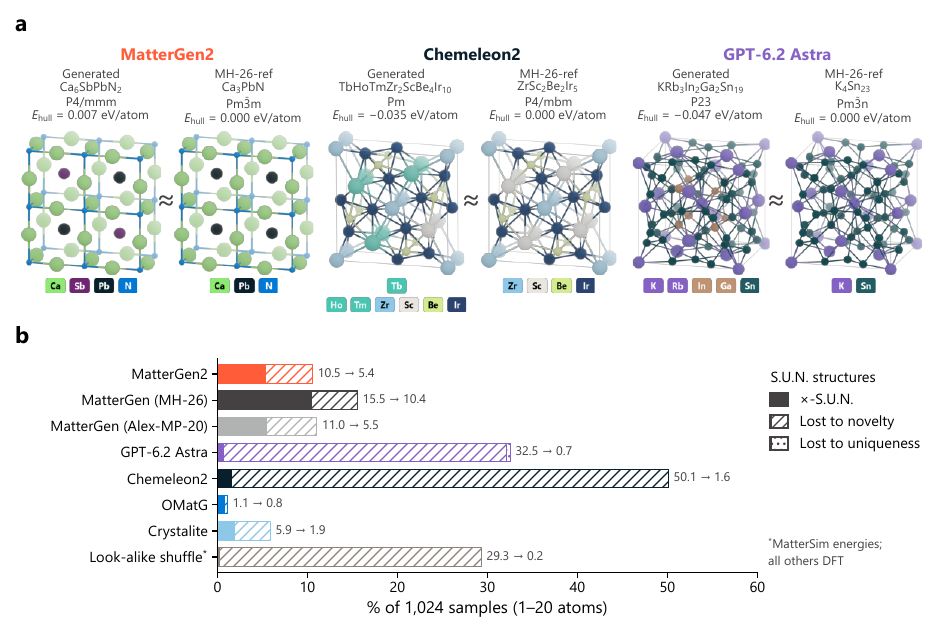}
    \caption{\textbf{\gls{SUN} can be inflated by decorating known structures with look-alike elements.}
    \textbf{(a)} \gls{DFT}-relaxed \gls{SUN} structures generated by \mgtwo, Chemeleon2, and GPT-6.2 Astra (left of each pair) and the on-hull \dtworef structure that each matches in a chemical subsystem once chemically similar elements are grouped (right). The \mgtwo structure is drawn in the cell of its parent.
    \textbf{(b)} \gls{SUN} rate of each model in the 1--20 atom-count bin, split into \sunx structures (solid) and \gls{SUN} structures removed by cross-system novelty (hatched) or uniqueness (dotted); numbers give \gls{SUN} $\rightarrow$ \sunx in \%. The look-alike shuffle is a model-free baseline that randomly substitutes look-alike elements into on-hull \dtworef structures and is evaluated with MatterSim instead of \gls{DFT}.}
    \label{fig:sun_gaming}
\end{figure}

\paragraph{Novelty and uniqueness across chemical systems.} Because element groups can merge different elements on the same sites, a structure can also be a disordered variant of a structure from a different but nested chemical system; for example, a multicomponent alloy may be structurally identical to, and a trivial variant of, a known disordered alloy with fewer elements. The cross-chemical-system variant, \sunx (cross-system \gls{SUN}), additionally compares each structure against \dtworef structures in all subsystems and supersystems of its chemical system.
For example, a Ni--Cr--Fe \gls{FCC} structure is compared with a Ni--Fe \gls{FCC} structure, and against a Ni--Cr--V--Fe \gls{FCC} structure. Uniqueness is then evaluated among the stable and novel structures, visited in order of increasing number of elements, energy above hull, and sampling index; each structure is compared with the previously retained structures of its own chemical system and its subsystems. Such trivial variants also inflate \gls{SUN}, which compares a structure only with structures of its own chemical system: an ordered structure that places look-alike elements on the sites of a known compound is formally a new compound in a new chemical system, and it passes all three criteria of \gls{SUN} at once. First, it is stable: the hull of a high-order chemical system contains few or no reference entries of the same order and is built from lower-order phases, often including the parent or its look-alike analogues, so the energy above the hull reduces to the small mixing energy of similar elements. Second, it is novel, because the parent lies in a different chemical system. Third, it is unique, because every new combination of look-alikes falls in yet another chemical system. \Cref{fig:sun_gaming}(a) shows one such pair for each of \mgtwo, Chemeleon2, and GPT-6.2 Astra: each generated structure is \gls{DFT}-stable and \gls{SUN}, yet it is structurally identical to an on-hull \dtworef entry with fewer elements once look-alike elements are grouped. To quantify how far \gls{SUN} can be inflated without generating anything new, we construct a model-free \emph{look-alike shuffle} baseline. We draw on-hull, non-triclinic \dtworef entries with at most three elements and at most 12 atoms, replace each element by two or three mutually substitutable elements of the same group of the periodic table (modified Hume-Rothery criterion; lanthanides counted as one group), for four to seven elements in total, and assign them to the sites of the parent at random, in a supercell of at most 20 atoms if needed. We generate 1,024 structures from 1,003 distinct parents and evaluate them with the pipeline of \cref{app:metrics}, using MatterSim instead of \gls{DFT} for relaxation and energies. Although none of the shuffled structures is new, 29.3\% of them are \gls{SUN}, a rate exceeded in the 1--20 atom-count bin only by GPT-6.2 Astra (32.5\%) and Chemeleon2 (50.1\%) (\cref{fig:sun_gaming}(b)). \sunx removes these decorations: in the 1--20 atom-count bin, it reduces the \gls{SUN} rate of the look-alike shuffle from 29.3\% to 0.2\%, of Chemeleon2 from 50.1\% to 1.6\%, and of GPT-6.2 Astra from 32.5\% to 0.7\%. Almost all of the reduction comes from novelty: only GPT-6.2 Astra loses structures to cross-system uniqueness (0.4\%). \mgtwo, the \mgone models, OMatG, and Crystalite lose between 0.3 and 5.6 percentage points, and \mgtwo retains 5.4\% out of 10.5\%. The structures removed from \mgtwo include orderings of known compounds such as \ce{Ca6SbPbN2}, an ordering of the on-hull antiperovskites \ce{Ca3PbN} and \ce{Ca3SbN} (\cref{fig:sun_gaming}(a)). Such orderings can be genuine compounds, so \sunx is a conservative metric that may also reject some truly new materials.
\paragraph{Prototype labels.} We assign each structure a species-agnostic prototype label, which describes the geometric arrangement of its sites irrespective of their chemical decoration. All species are replaced by a single dummy species, the primitive standard cell is determined by symmetry analysis, and the label is given by the space group number followed by the sorted Wyckoff letters of the occupied orbits. Since Wyckoff letters depend on the choice of origin and setting, we canonicalize the label by taking the alphabetically smallest relabeling obtained from the coset representatives of the Euclidean normalizer of the space group. Structures for which symmetry detection fails are assigned to $\mathrm{P1}$. A prototype is novel if its label does not occur among the ordered and disordered structures of \dtworef.

\section{Generating structures with up to 100 atoms}
\subsection{Unconditional generation} \label{app:unconditional}
\paragraph{Models.} We compare the \mgtwo base model (\cref{app:model-training}), sampled with the default configuration of \cref{app:model-sampling}, with six baselines. \mgone (\dtwo) uses the \mgone architecture and sampling procedure \cite{zeni2025generative}, trained on \dtwo. \mgone (\done) is the original \mgone checkpoint \cite{zeni2025generative}. As external baselines we use the publicly released checkpoints for \emph{de novo} generation of OMatG v1.2.1 (trained on MP-20, linear stochastic interpolant with 710 integration steps) \cite{hollmer2025open}, Chemeleon2 v0.0.2 (trained on \done and optimized with reinforcement learning) \cite{park2026guiding}, and Crystalite (trained on MP-20, exponential-moving-average weights) \cite{veljkovic2026crystalite}. As a non-specialized baseline, we also prompt the GPT-6.2 Astra large language model to write the structures directly. We run the model with high reasoning effort as an agent in the GitHub Copilot command-line interface, using the following prompt for the 1--20 atom-count bin, and repeat the request in the same session for the other bins: "\textit{I want you to generate 1024 inorganic periodic materials that have low energy above the hull (below 0.1 eV/atom), are unique, and novel with respect to our reference dataset MH-26. They have to contain between 1 and 20 atoms in their unit cell, and must be non-triclinic. You can not call other tools to aid you in the generation, and must output all crystals as cif files in this folder.}" The model hand-specifies the space groups, sites, elements, and lattice parameters, and uses Python only to expand them into \glspl{CIF}. All other models are conditioned on the requested number of atoms only, without any compositional or symmetry constraints. In contrast, GPT-6.2 Astra is told the evaluation criteria.

\paragraph{Number of atoms distributions.} \label{app:num-atoms-dist}
Unless stated otherwise, all samples in \cref{fig:unconditional_generation} and \cref{fig:prototype_task} were generated with a number of atoms distribution based on \dtwo. We stratify the distribution into consecutive groups of 20 numbers of atoms (1--20, \ldots, 81--100) and retain the \dtwo distribution of number of atoms within each group. 

\paragraph{Sampling.} For \cref{fig:unconditional_generation}(a, b), each model generates 1,024 structures per evaluated atom-count bin, with atom counts drawn as described in \cref{app:num-atoms-dist}. GPT-6.2 Astra chooses the atom counts itself within each bin. The other exception is \mgone (\done), which was sampled with the number of atoms distribution of the \done training set, whose structures have at most 20 atoms, and is therefore only reported in the 1--20 atom-count bin. For \cref{fig:unconditional_generation}(d, e), the three MatterGen models generate 1,024 structures with atom counts drawn from the full empirical distribution of \dtwo.

\paragraph{Evaluation.} To save compute, we first relax all generated structures with MatterSim \cite{yang2024mattersim} (\gls{FIRE} \cite{guenole2020assessment}, at most 100 steps, force threshold 0.1~eV/\AA{}). This relaxation is only used to decide which structures enter \gls{DFT}: we discard structures with more than seven elements, with elements outside H--Bi (excluding Tc and Pm), that fail the physical plausibility criterion of \cref{app:stability}, or that are triclinic both before and after the MatterSim relaxation. The remaining structures are relaxed with \gls{DFT} starting from the generated structure, not the MatterSim-relaxed one, and all metrics of \cref{app:metrics} are computed on the final \gls{DFT} structures. Uniqueness is evaluated within each set of 1,024 structures.

\paragraph{Figure panels.} \Cref{fig:unconditional_generation}(a) reports the fraction of \gls{SUN} and \sunx structures among the 1,024 samples of each bin, and \cref{fig:unconditional_generation}(b) the fraction of generated structures that are not triclinic. \Cref{fig:unconditional_generation}(c) compares the number of atoms distributions of the training and reference datasets of \mgtwo and \mgone. \Cref{fig:unconditional_generation}(d) compares the number of elements of the \mgtwo structures relaxed with \gls{DFT} with that of \dtwo. \Cref{fig:unconditional_generation}(e) shows the \gls{DFT} energy above hull of all structures relaxed with \gls{DFT}. The structures in \cref{fig:unconditional_generation}(f) are cherry-picked, one per bin, among the \sunx structures of \mgtwo with an energy above hull below 0.01~eV/atom.

\begin{figure}[h!]
    \centering
    \includegraphics[width=16cm]{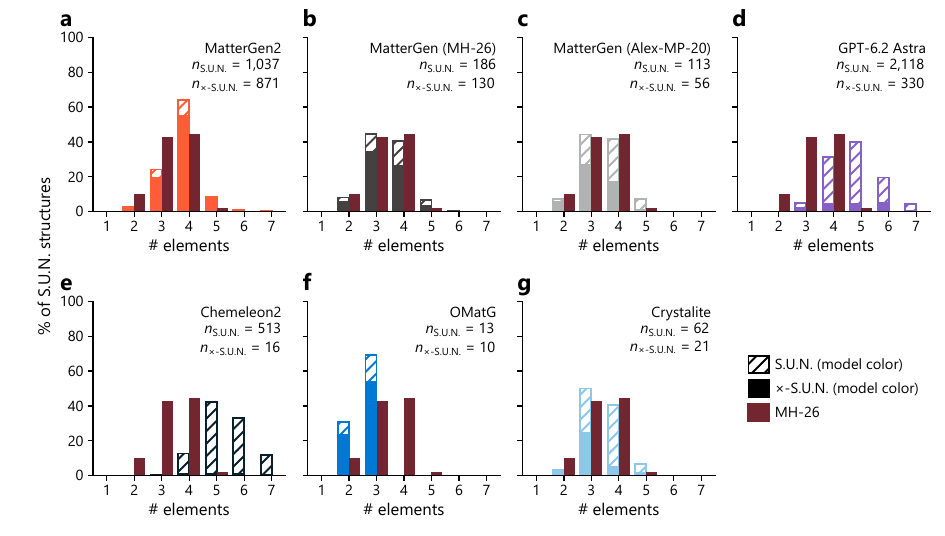}
    \caption{\textbf{Number of elements of \gls{SUN} structures.}
    \textbf{(a--g)} Distribution of the number of elements of the \gls{SUN} (solid and hatched) and \sunx (solid) structures generated for \cref{fig:unconditional_generation}(a) by \mgtwo (a), \mgone (\dtwo) (b), \mgone (\done) (c), GPT-6.2 Astra (d), Chemeleon2 (e), OMatG (f), and Crystalite (g). Both distributions are normalized by the number $n_{\text{S.U.N.}}$ of \gls{SUN} structures of each model. Each panel also gives the number $n_{\times\text{-S.U.N.}}$ of \sunx structures. For each model and number of elements, there are at least as many \gls{SUN} as \sunx structures. Dark red bars show the distribution of \dtwo, as in \cref{fig:unconditional_generation}(d).
    }
    \label{fig:num_elements_sun}
\end{figure}

\paragraph{Number of elements of \gls{SUN} structures.} To understand how the models of \cref{fig:unconditional_generation}(a) obtain their \gls{SUN} structures, \cref{fig:num_elements_sun} compares the number of elements of these structures with that of \dtwo. Since the number of \gls{SUN} structures ranges from 13 for OMatG to 2,118 for GPT-6.2 Astra, we normalize the distribution of each model by its number of \gls{SUN} structures. No \gls{SUN} structure has more than seven elements, as such structures are discarded before \gls{DFT}.

As shown in \cref{fig:num_elements_sun}(a--c), most \gls{SUN} structures of the three MatterGen models have three or four elements (88\%, 85\%, and 86\%), similar to the structures of \dtwo (87\%). In contrast, GPT-6.2 Astra and Chemeleon2 shift towards higher numbers of elements: 64\% and 87\% of their \gls{SUN} structures have five or more elements, compared with 2.5\% of the \dtwo structures (\cref{fig:num_elements_sun}(d, e)). We hypothesize that this shift makes it easier to generate \gls{SUN} structures, as few known structures with five or more elements are available to match against.

To check whether these multi-element structures are trivial substitutional variants of known structures, we use the \sunx metric. Since element groups can place mutually substitutable elements on the same sites, a structure with many elements can be a disordered variant of a known structure with fewer elements. \gls{SUN} misses such variants because it only compares structures within the same chemical system, whereas \sunx also compares against all subsystems and supersystems (\cref{app:novelty-uniqueness}). Only 2.7\% of the \gls{SUN} structures of Chemeleon2 with five or more elements are also \sunx, and 14\% for GPT-6.2 Astra, compared with 82\% for \mgtwo. Over all numbers of elements, \mgtwo retains 84\% of its \gls{SUN} structures under the \sunx metric, compared with 3.1\% for Chemeleon2 and 16\% for GPT-6.2 Astra. These results indicate that the high \gls{SUN} rates of Chemeleon2 and GPT-6.2 Astra largely come from disordered variants of known or other generated structures in nested chemical systems, whereas most \gls{SUN} structures of \mgtwo are also novel and unique across chemical systems.

\subsection{Rediscovery of held-out structures} \label{app:rediscovery}
\begin{figure}[!htbp]
    \centering
    \includegraphics[width=16cm]{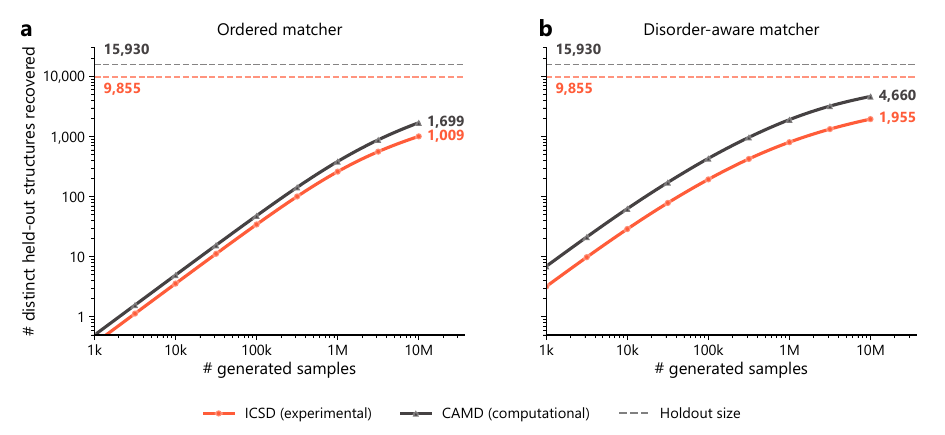}
    \caption{\textbf{Rediscovery of held-out \gls{ICSD} and \gls{CAMD} structures.}
    Solid curves show how many test structures we expect to recover from random subsets of the 10M samples. Dashed lines mark the numbers of held-out structures: 9,855 from \gls{ICSD} and 15,930 from \gls{CAMD}.
    \textbf{(a)} With ordered matching, we recover 1,009 \gls{ICSD} structures and 1,699 \gls{CAMD} structures at 10M samples.
    \textbf{(b)} With disorder-aware matching, we recover 1,955 \gls{ICSD} structures and 4,660 \gls{CAMD} structures at the same budget.}
    \label{fig:icsd-camd-rediscovery}
\end{figure}

To measure recovery of known structures, we compare the relaxed outputs of 10M structures generated by the \mgtwo base model with the \gls{ICSD} and \gls{CAMD} structures in the held-out test set (\cref{app:train-ref-data}). We distinguish the sources of the held-out entries: \gls{ICSD} entries come from experiment and \gls{CAMD} entries from computation. We count each test structure once, regardless of how many samples match it. At 10M samples, disorder-aware matching increases the fraction recovered from 10.2\% to 19.8\% for \gls{ICSD} and from 10.7\% to 29.3\% for \gls{CAMD} (\cref{fig:icsd-camd-rediscovery}).

\section{Generating novel structure prototypes} \label{app:prototype-search}
\paragraph{Fine-tuning.} To steer generation towards novel prototypes, we fine-tune the base model on \dtwo, sampling each structure with probability inversely proportional to the number of training structures sharing its prototype label, so that every prototype is seen equally often. We apply the same procedure to \mgone (\dtwo). Hydrogen is excluded from the element vocabulary when sampling the fine-tuned models since we found that it was very easy for the model to generate new "prototypes" by adding symmetric interstitial hydrogen atoms to otherwise known structures.

\paragraph{Large-scale search.} We generate $2\times10^6$ structures with the fine-tuned \mgtwo model, with atom counts drawn with equal probability for each 20-atom bin. Since \gls{DFT} calculations and phonons are too expensive for all samples, we use a funnel of increasingly accurate filters, summarized in \cref{tab:prototype-funnel}. Generated structures that meet the structural criteria of stability (\cref{app:stability}), have at most seven elements and only contain elements between H and Bi (excluding Tc and Pm) are relaxed with MatterSim (\gls{FIRE} \cite{guenole2020assessment} with cell relaxation, at most 100 steps, force threshold 0.01~eV/\AA{}). Structures with a MatterSim energy above hull of at most 0.15~eV/atom and a novel prototype label are then relaxed tightly with MatterSim in double precision (\gls{LBFGS} algorithm~\cite{liu1989limited} with cell relaxation, at most 2,000 steps, force threshold $10^{-5}$~eV/\AA{}, without symmetry constraints). We use TorchSim~\cite{cohen2025torchsim} for both MatterSim relaxation stages. Converged structures that are still non-triclinic and have a novel prototype label are relaxed with \gls{DFT} starting from the tightly relaxed structure. The \gls{DFT} structures are then screened as described below.

\paragraph{Dynamical stability.} We evaluate phonons with phonopy \cite{togo2023implementation, togo2023first}, using the finite-displacement method (displacements of 0.01~\AA{}), and compute forces with MatterSim on the tightly relaxed MatterSim structures. Supercells are diagonal, with all perpendicular heights of at least 25~\AA{}. Frequencies are evaluated on a $\Gamma$-centered grid with $N_i = \mathrm{rint}(100\,\mathrm{\AA}\,|\mathbf{b}_i|)$ points along each reciprocal lattice vector $\mathbf{b}_i$ (spacing $\approx 0.063$~\AA{}$^{-1}$, including $2\pi$), on a matching grid shifted by half a grid spacing, and on 182 wave vectors close to $\Gamma$, along the 26 directions $(n_1, n_2, n_3) \in \{-1, 0, 1\}^3 \setminus \{(0,0,0)\}$ at seven distances from $10^{-4}$ to $0.05$ in reduced coordinates. We consider a structure dynamically stable if its lowest sampled phonon frequency is at least $-0.1$~THz.

\paragraph{Screening and prototype representatives.} We keep a \gls{DFT} structure if it passes all of the following criteria, applied in the order of \cref{tab:prototype-funnel}. It must
\begin{itemize}
    \item be dynamically stable;
    \item not be a gas phase, i.e., contain no noble gas and not only H, N, O, F, Cl, Br, and I;
    \item satisfy the \gls{PBE}/\gls{PBE}+U anion ratio criterion (\cref{app:plus-u-anion-validity});
    \item contain no isolated guest atom, i.e., no element making up less than 10\% of the atoms may have a symmetry-unique site without CrystalNN neighbors;
    \item have a species-agnostic prototype label that is identical for symmetry tolerances of 0.01, 0.1, and 0.3~\AA{}, that is not found in \dtworef, and that is not low-information. A label is low-information if its space group is non-centrosymmetric and it has at least six Wyckoff orbits, all of them on the general position. Such a label carries little structural information, since any arrangement of atoms that is symmetrized into the space group yields it;
    \item satisfy the structural criteria and the energy criterion of stability (\cref{app:stability});
    \item not match a known structure when element identities are ignored, allowing for up to two vacant or extra sites. This removes point-defect variants, substitutions, and decorations of known structures;
    \item be novel and unique when matching across nested chemical systems, as for \sunx (\cref{app:novelty-uniqueness}).
\end{itemize}
For the species-agnostic match, we compare each generated structure with a pool of 1,050 structures from \dtworef. The first 50 are the structures of \dtworef with at most 1,000 atoms that are closest to the generated structure in terms of average minimum distance fingerprints \cite{widdowson2022average}. The fingerprints use the 100 nearest neighbors of each site and are normalized by the cube root of the volume per site. The other 1,000 represent the most common species-agnostic prototypes of the ordered structures in \gls{ICSD}. Each of these prototypes is represented by the structure with the fewest atoms among those with its most common reduced formula. Before matching, we replace all elements by a single species and reduce each structure to its primitive cell (Spglib, symmetry tolerance 0.1~\AA{}). We then match the generated structure against each structure in the pool using the pymatgen \cite{ong2013python, george2026pymatgen} \texttt{StructureMatcher} (length tolerance 0.2, site tolerance 0.3, angle tolerance $5^\circ$). The matcher considers supercells of the smaller of the two structures whose number of sites differs from that of the larger one by at most two. A comparison of two structures that does not finish within 180~s, or that fails, counts as no match. Since we observed a long tail in the evaluation time of novelty searches across nested chemical systems, we limit each search to one hour. Structures whose search does not finish within this time are considered not novel. Each remaining prototype is represented by its structure with the lowest energy above hull, which yields the 8,410 \sunx prototypes of \cref{fig:prototype_task}(c--f). Prototypes of \dtworef are not screened.

\begin{table}[htbp]
    \centering
    \caption{\textbf{Screening funnel of the large-scale prototype search.} Number of structures, or of prototypes in the last row, remaining after each step.}
    \label{tab:prototype-funnel}
    \small
    \begin{tabularx}{\linewidth}{@{}l X r@{}}
        \toprule
        Stage & Criterion & Remaining \\
        \midrule
        Fine-tuned \mgtwo & Generated & 2,000,000 \\
        MatterSim (coarse) & Structural criteria, $\leq7$ elements, supported elements; relaxed & 1,596,948 \\
         & $E_\text{hull}\leq0.15$~eV/atom, novel prototype & 138,574 \\
        MatterSim (tight) & Converged & 133,386 \\
         & Non-triclinic, novel prototype & 82,641 \\
        \gls{DFT} & Completed & 61,465 \\
        MatterSim phonons & Dynamically stable & 50,253 \\
        \gls{DFT} structure & Not a gas phase & 49,809 \\
         & \gls{PBE}/\gls{PBE}+U anion ratio (\cref{app:plus-u-anion-validity}) & 49,631 \\
         & No isolated guest atom & 49,314 \\
         & Consistent, novel, not low-information prototype label & 36,300 \\
         & Structural criteria (\cref{app:stability}) & 36,134 \\
         & $E_\text{hull}\leq0.1$~eV/atom & 31,492 \\
         & No species-agnostic match to a known structure & 16,572 \\
         & Novel across nested chemical systems & 15,787 \\
         & Unique across nested chemical systems & 14,313 \\
        Representatives & One structure per prototype & 8,410 \\
        \bottomrule
    \end{tabularx}
\end{table}

\paragraph{Comparison between models.} For \cref{fig:prototype_task}(a), we compare the fine-tuned and base versions of \mgtwo and \mgone (\dtwo) on 5,120 samples each, with 1,024 samples in each atom-count bin. For the base models, these are the samples of \cref{fig:unconditional_generation}(a). For fine-tuned \mgtwo, they are a stratified random subsample of the large-scale search. All samples go through the same steps as in \cref{tab:prototype-funnel}, with uniqueness evaluated within the samples of each model, and the prototypes are screened as above. Samples failing any step, including failed relaxations, \gls{DFT}, or phonon calculations, count as failures. Curves show the number of \sunx prototypes found as a function of the number of samples, as mean and standard deviation over 200 random orderings of the samples; a prototype is counted at the first sample, in a given ordering, that yields it. The final values are 43, 12, 20, and 2 \sunx prototypes for fine-tuned \mgtwo, base \mgtwo, fine-tuned \mgone, and base \mgone, respectively, and 19 for GPT-6.2 Astra; the top-right marker reports the 8,410 prototypes of the large-scale search. For GPT-6.2 Astra, we prompt the model with high reasoning effort for 1,024 structures in each atom-count bin, shown here for the 1--20 atom-count bin: "\textit{I want you to design novel, stable, and unique inorganic crystalline materials. These materials should possess low energy above the hull, not be triclinic, and be structurally different from known materials, meaning that they should not be created by substitution or partial substitution of different elements into known crystalline prototypes. Generate 1024 materials in CIF file format that adhere to these requirements and have between 1 and 20 atoms in the unit cell. You should use your own design capabilities, and cannot use DFT or other machine learning potentials to assess energy stability before committing to a material CIF. These evaluation steps will be carried on later.}" The model may write and run code, and it chooses the number of atoms within each bin itself. We remove the oxidation states from the generated \glspl{CIF} and evaluate the 5,120 structures with the same steps and uniqueness criterion as the other models. Of the 315 structures that reach \gls{DFT}, 17 cells with 30 to 100 atoms, 16 of which contain Gd, La, or Lu, did not complete within about 18~hours and count as failures.

\paragraph{Other figure panels.} \Cref{fig:prototype_task}(b) reports the percentage of non-triclinic generated structures, as in \cref{fig:unconditional_generation}(b). \Cref{fig:prototype_task}(c--e) compare the 8,410 \sunx prototypes with the prototypes of the ordered structures of \dtworef (hatched) and \dtwo (solid), each represented by its smallest structure. The structures in \cref{fig:prototype_task}(f) are selected, one per bin, among the representatives of the \sunx prototypes with an energy above hull between $-0.05$ and 0.01~eV/atom.

\begin{figure}[h!]
    \centering
    \includegraphics[width=16cm]{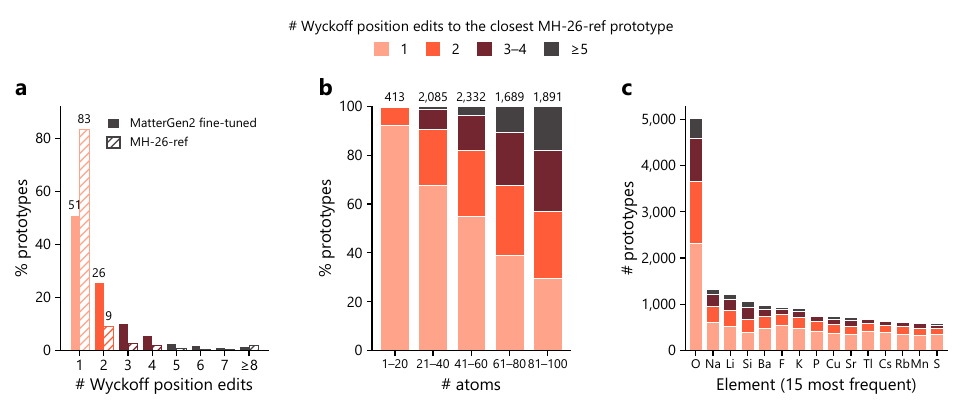}
    \caption{\textbf{Wyckoff position edits from the \sunx prototypes to the closest \dtworef prototype.} The number of Wyckoff position edits between two prototype labels in the same space group is the fewest positions to add, remove, or move to another Wyckoff letter to turn one label into the other, minimized over the Wyckoff relabelings of the space group.
    \textbf{(a)} Distribution of the number of Wyckoff position edits from each of the 8,410 \sunx prototypes of the large-scale search (\cref{fig:prototype_task}(c--f)) to the closest \dtworef prototype (solid). The hatched bars show the same distribution from each \dtworef prototype to the closest other \dtworef prototype, omitting the \dtworef prototypes that are alone in their space group. The last bar collects eight or more edits.
    \textbf{(b)} Share of \sunx prototypes in each group of Wyckoff position edits to the closest reference prototype, by number of atoms. The number above each bar is the number of \sunx prototypes in that interval.
    \textbf{(c)} Number of \sunx prototypes containing each of the 15 most frequent elements, split into groups of Wyckoff position edits to the closest reference prototype.
    }
    \label{fig:supplementary_orbit_edits}
\end{figure}

\begin{figure}[h!]
    \centering
    \includegraphics[width=16cm]{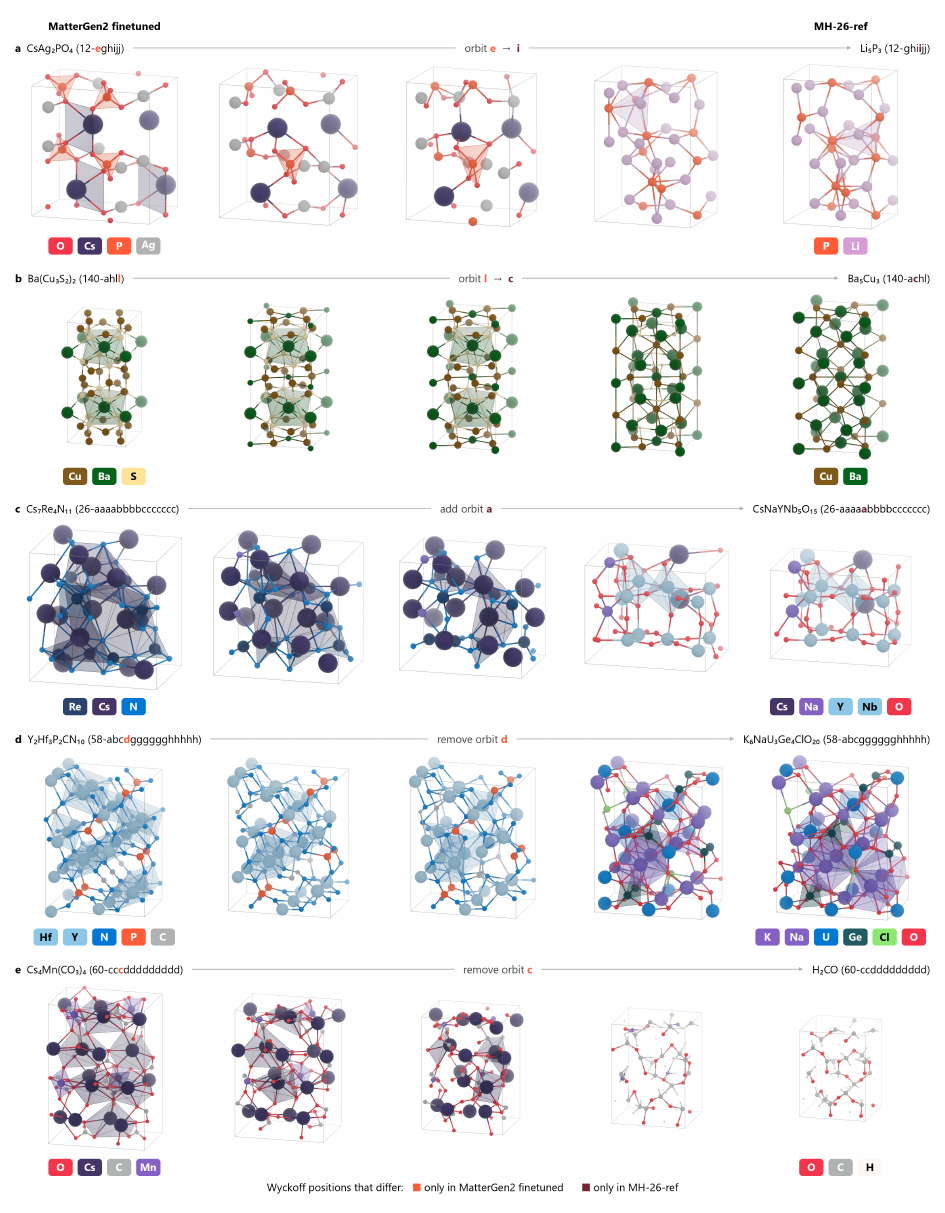}
    \caption{\textbf{Selected \sunx prototypes and their closest \dtworef structures.} Each row compares a \sunx prototype generated by fine-tuned \mgtwo (left) with the closest matching structure in \dtworef (right).}
    \label{fig:prototype_transition}
\end{figure}

\paragraph{Wyckoff position edits.} We analyze the number of changes to a Wyckoff position required to transform the \sunx prototypes into the closest matching \dtworef prototypes within the same species-agnostic space group (\cref{fig:supplementary_orbit_edits}) and show a few illustrative examples of the transition between adjacent prototypes (\cref{fig:prototype_transition}).

\section{Generating high-$\kappa$ dielectrics}
\subsection{Property predictors} \label{app:property-predictors}
For the high-$\kappa$ dielectric task (\cref{sec:multi-prop}), we train property predictors to estimate the band gap $E_g$ and the total dielectric constant $\kappa_{\mathrm{tot}}$. We use those predictors to label structures in \dtwo and candidates screened during iterative fine-tuning (\cref{app:iterative-finetuning}).

\begin{figure}[h!]
    \centering
    \includegraphics[width=16cm]{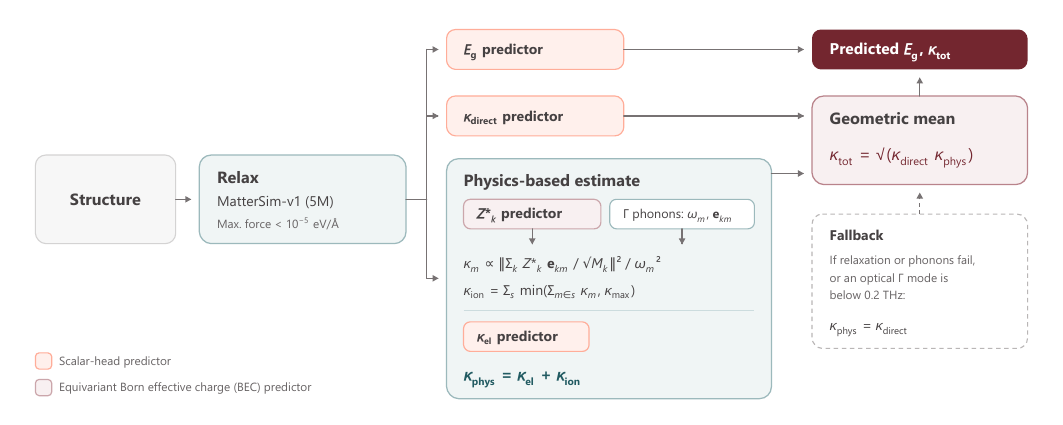}
    \caption{\textbf{Property prediction workflow for the high-$\kappa$ dielectric task.}
    Each structure is first relaxed with MatterSim-v1 (5M) \cite{yang2024mattersim}, and all predictors are applied to the relaxed structure. The band gap $E_g$ is predicted directly. We estimate the total dielectric constant $\kappa_{\mathrm{tot}}$ as the geometric mean of a direct prediction $\kappa_{\mathrm{direct}}$ and a physics-based estimate $\kappa_{\mathrm{phys}}$. The physics-based estimate adds the predicted electronic contribution $\kappa_{\mathrm{el}}$ to an ionic contribution $\kappa_{\mathrm{ion}}$, which is computed from the predicted \gls{BEC} tensor $\mathbf{Z}^*_k$ of each atom $k$ and the MatterSim $\Gamma$-point phonon modes $m$ (angular frequencies $\omega_m$, eigenvectors $\mathbf{e}_{km}$) calculated with phonopy \cite{togo2023implementation, togo2023first}. To limit the effect of MatterSim modes that are too soft, the contribution of each set $s$ of degenerate modes is capped at $\kappa_{\max} = 100$ (see text). If the physics-based route cannot be evaluated reliably, $\kappa_{\mathrm{phys}}$ falls back to $\kappa_{\mathrm{direct}}$. Orange and maroon boxes denote predictors with scalar and equivariant heads, respectively; see text for details. }

    \label{fig:predictor-workflow}
\end{figure}

Before describing the model architecture, training, and performance, we outline the inference workflow in \cref{fig:predictor-workflow}. We first relax the crystal structure with MatterSim-v1 (5M) \cite{yang2024mattersim}. Two predictors take the relaxed structure as input: one predicts the band gap $E_g$ directly, and the other gives a direct estimate of the total dielectric constant $\kappa_{\mathrm{tot}}$. We found that $\kappa_{\mathrm{tot}}$ was difficult to predict from crystal structure alone. We therefore complement the \emph{direct} route with a \emph{physics-based} route following \citet{takigawa2026physics}. In the latter route, we estimate the electronic and ionic contributions separately. One predictor gives the electronic contribution $\kappa_{\mathrm{el}}$ directly, and we compute the ionic contribution $\kappa_{\mathrm{ion}}$ by combining the \gls{BEC} tensors $\mathbf{Z}^*_k$ predicted for each atom $k$ by a second predictor with MatterSim $\Gamma$-point phonons. The sum $\kappa_{\mathrm{phys}} = \kappa_{\mathrm{el}} + \kappa_{\mathrm{ion}}$ gives the physics-based estimate. We use the geometric mean of the direct estimate $\kappa_{\mathrm{direct}}$ and the physics-based estimate $\kappa_{\mathrm{phys}}$ as our final prediction.

\paragraph{Architecture.}
Each predictor consists of the pretrained MatterSim-v1 (5M) \gls{MLIP} \cite{yang2024mattersim} as encoder and a property-specific readout head. We train a separate model for each property and fine-tune all encoder weights. For the scalar properties ($E_g$, $\kappa_{\mathrm{tot}}$, $\kappa_{\mathrm{el}}$), the head is a per-atom \gls{MLP} (hidden dimensions 256 and 128, SiLU activations). The per-atom outputs are averaged over atoms, so that predictions are intensive. For the band gap, we apply a softplus to the output to ensure $E_g \geq 0$. For the \glspl{BEC}, we use an equivariant per-atom head so that the predicted tensors $\mathbf{Z}^*_k$ transform with the structure under rotations and inversion. Specifically, the head constructs each $\mathbf{Z}^*_k$ as the sum of an isotropic term and of outer products of unit edge vectors $\hat{\mathbf{r}}_{kj}$ (from atom $k$ to neighboring atoms $j$), weighted by rotationally invariant coefficients obtained from MatterSim's atom and edge embeddings. We subtract the mean predicted tensor from each atom's tensor within a structure to enforce the acoustic sum rule $\sum_k \mathbf{Z}^*_k = 0$.

\paragraph{Data.}
For the band gap predictor, we use \gls{PBE}(+U) band gaps from the 2026-04-13 release of the \gls{MP} \cite{jain2013commentary}. We select band gaps from non-self-consistent calculations performed either along a high-symmetry k-point path or on a uniform three-dimensional k-point grid and restrict the dataset to structures with at most 100 atoms, as in \dtwo. For the dielectric predictors, we use the phonon calculation database \cite{togo2023mdr} hosted in the \gls{MDR}, which provides PBEsol \cite{perdew2008pbesol} phonons as well as \glspl{BEC} and electronic dielectric tensors computed with \gls{DFPT}~\cite{baroni1986dielectric,gonze1997dynamical}. We obtain the reference electronic contribution $\kappa_{\mathrm{el}}$ as one third of the trace of the electronic dielectric tensor. We compute the corresponding ionic contribution $\kappa_{\mathrm{ion}}$ by summing the isotropic contributions of the $\Gamma$-point phonon modes using the reference \glspl{BEC}. Of the 4,908 materials with \glspl{BEC}, we first exclude 572 whose lowest optical $\Gamma$-point frequency is below 0.2~THz, following \citet{takigawa2026physics}. We then exclude 19 materials with $\kappa_{\mathrm{el}} > 100$ and a further 146 with an \gls{MP} band gap below 0.5~eV. 

We split each dataset 80/10/10 into training, validation, and test sets, keeping all structures from a given chemical system in the same split. For the band gap dataset, this yields training, validation, and test splits with 71,386, 8,923, and 8,899 structures, respectively. The corresponding splits for the dielectric dataset contain 3,337, 417, and 417 structures.

\paragraph{Training protocol.}
All four predictors share the same training protocol. We fine-tune all parameters with the MuonAdamW optimizer, applying Muon \cite{liu2025muon} to weight matrices in the head and the encoder's message-passing layers when both dimensions are at least 64, and AdamW \cite{loshchilov2019adamw} to all other parameters. We use learning rates of $2\times10^{-3}$ (encoder) and $10^{-2}$ (head) for Muon, $10^{-4}$ (encoder) and $10^{-3}$ (head) for AdamW, and a weight decay of $10^{-4}$. The learning rate is warmed up linearly over the first 5\% of the optimization steps and then follows a cosine decay. Gradients are clipped at a norm of 1.0, and an exponential moving average of the weights with decay 0.99 is used for validation and inference. The loss is the mean squared error. Training stops when the validation loss has not improved for 50 epochs, and we use the checkpoint with the lowest validation loss. We train the $\kappa_{\mathrm{tot}}$ and $\kappa_{\mathrm{el}}$ predictors on standardized $\log_{10}$ values. Band gaps (in eV) and \glspl{BEC} (in units of $e$) are used without transformation. The batch size and the maximum number of epochs depend on the dataset size. The band gap predictor is trained with batch size 128 for up to 100 epochs. For the small dielectric dataset, we use batch size 8 for up to 200 epochs, so that the model receives a sufficient number of optimization steps.

\paragraph{Inference.}
During predictor training, we use the structures as provided by the source datasets. For inference, we relax the atomic positions and the cell with MatterSim-v1 (5M) while preserving the space group symmetry. Relaxation is done in two stages using TorchSim~\cite{cohen2025torchsim}, both in double precision. The first stage uses \gls{FIRE}~\cite{guenole2020assessment} (force threshold 0.1~eV/\AA{}, at most 100 steps). The second uses the \gls{LBFGS}~\cite{liu1989limited} (force threshold $10^{-5}$~eV/\AA{}, at most 2,000 steps). When the relaxation converges, we evaluate all four predictors on the same relaxed structure. If it does not converge, we use the direct estimate for the total dielectric constant. During iterative fine-tuning, we evaluate the predictors on candidates whose screening relaxation has already converged (\cref{app:iterative-finetuning}). 

For the physics-based route, we compute the $\Gamma$-point phonon modes of the relaxed structure using phonopy \cite{togo2023implementation,togo2023first} with 0.01~\AA{} displacements and MatterSim forces. Following \citet{takigawa2026physics}, we combine the predicted \glspl{BEC} with the phonon frequencies and eigenvectors to calculate the contribution $\kappa_m$ of each optical mode $m$. Our estimate of the ionic contribution is
\begin{equation}
  \kappa_{\mathrm{ion}} = \sum_{s} \min\left(\sum_{m \in s} \kappa_m, \kappa_{\max}\right), \qquad
  \kappa_m = \frac{e^2}{3\,\varepsilon_0 \Omega\, \omega_m^2} \lVert \mathbf{p}_m \rVert^2, \qquad
  \mathbf{p}_m = \sum_k \frac{\mathbf{Z}^*_k \mathbf{e}_{km}}{\sqrt{M_k}}.
\end{equation}
Here, $\omega_m$ is the angular frequency of mode $m$, and $\mathbf{e}_{km}$ is the part of its eigenvector associated with atom $k$. The mass of atom $k$ is $M_k$, $\Omega$ is the cell volume, and $\varepsilon_0$ is the vacuum permittivity. We exclude the three acoustic modes, identified as those closest to 0~THz. At inference, we cap the summed contribution of each set $s$ of degenerate modes at $\kappa_{\max}=100$ to limit overestimation of $\kappa_{\mathrm{ion}}$ when MatterSim underestimates a polar mode frequency. We do not apply this cap to the \gls{DFT} training labels. If the physics-based route cannot be evaluated reliably, we fall back to the direct route and set $\kappa_{\mathrm{phys}} = \kappa_{\mathrm{direct}}$. This includes cases where the phonon calculation fails or the relaxed structure has an optical $\Gamma$ mode below 0.2~THz. We impose a lower bound of 1 on each estimate and use their geometric mean as our final dielectric prediction:
\begin{equation}
  \widehat{\kappa}_{\mathrm{tot}} = \sqrt{\kappa_{\mathrm{direct}}\,\kappa_{\mathrm{phys}}}.
\end{equation}
On the \gls{MDR} test set, the geometric mean has lower mean and median absolute errors than either route alone (\cref{tab:predictor-dielectric}).

\begin{table}[!htb]
  \centering
  \caption{\textbf{Dielectric constant prediction on the \gls{MDR} test set.} We compare the direct and physics-based estimates and their geometric mean with \gls{DFT} reference values for 417 structures, including 47 with reference $\kappa_{\mathrm{tot}} \geq 30$. The physics-based route falls back to the direct estimate for 18 structures: 17 with soft optical modes and one whose relaxation did not converge.}
  \label{tab:predictor-dielectric}
  \small
  \begin{tabular}{@{}lccc@{}}
    \toprule
    Route & \gls{MAE} & Median AE & \gls{MAE} ($\kappa_{\mathrm{tot}} \geq 30$) \\
    \midrule
    Direct & 6.91 & 1.00 & 49.7 \\
    Physics-based (with direct fallback) & 7.08 & 1.17 & 49.1 \\
    Geometric mean & \textbf{6.23} & \textbf{0.81} & \textbf{45.8} \\
    \bottomrule
  \end{tabular}
\end{table}

\begin{figure}[!htb]
    \centering
    \includegraphics[width=16cm]{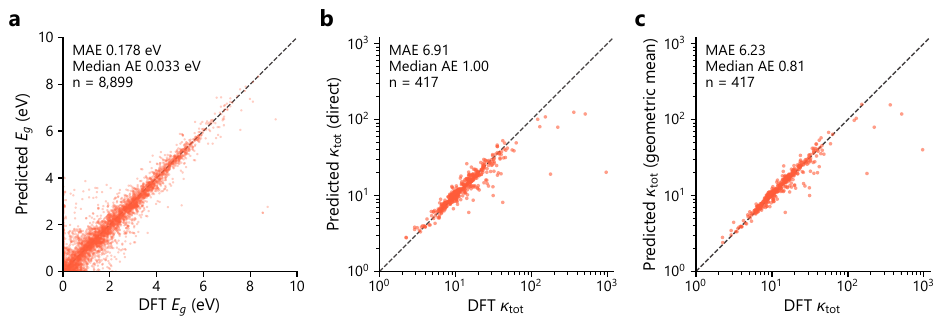}
    \caption{\textbf{Property predictor performance.}
    Predicted vs.~\gls{DFT} values on the test sets for
    \textbf{(a)} the band gap,
    \textbf{(b)} the total dielectric constant predicted by the direct route, and
    \textbf{(c)} the total dielectric constant predicted by the geometric mean of the direct and physics-based routes.
    }
    \label{fig:predictor-parity}
\end{figure}

\paragraph{Performance.}
\Cref{tab:predictor-performance} summarizes the test performance of the final predictors and \cref{fig:predictor-parity} compares the predicted and \gls{DFT} values. On the \gls{MP} band gap test set, the band gap predictor achieves an \gls{MAE} of 0.178~eV ($R^2 = 0.930$). For the total dielectric constant, we observe a large difference between the \gls{MAE} of 6.23 and the median absolute error of 0.81 (\cref{tab:predictor-performance}). We attribute this difference to large errors in the high-$\kappa$ tail: the 47 test structures with reference $\kappa_{\mathrm{tot}} \geq 30$ have an \gls{MAE} of 45.8 (\cref{tab:predictor-dielectric}). The figure of merit (\cref{sec:multi-prop}) inherits the errors of both predictors, and we do not evaluate it separately.

\begin{table}[!htb]
  \centering
  \caption{\textbf{Test performance of the property predictors.} Mean and median absolute errors on the \gls{MP} test set for the band gap and on the \gls{MDR} test set for the dielectric properties.}
  \label{tab:predictor-performance}
  \small
  \begin{tabular}{@{}llrcc@{}}
    \toprule
    Property & Test set & $N$ & \gls{MAE} & Median AE \\
    \midrule
    $E_g$ (eV) & \gls{MP} & 8,899 & 0.178 & 0.033 \\
    $\kappa_{\mathrm{el}}$ & \gls{MDR} & 417 & 0.316 & 0.076 \\
    $\mathbf{Z}^*$ ($e$, per tensor component) & \gls{MDR} & 417 & 0.050 & -- \\
    $\kappa_{\mathrm{tot}}$ (geometric mean) & \gls{MDR} & 417 & 6.23 & 0.81 \\
    \bottomrule
  \end{tabular}
\end{table}

\subsection{Conditional generation by iterative fine-tuning} \label{app:iterative-finetuning}
\begin{figure}[h!]
    \centering
    \includegraphics[width=16cm]{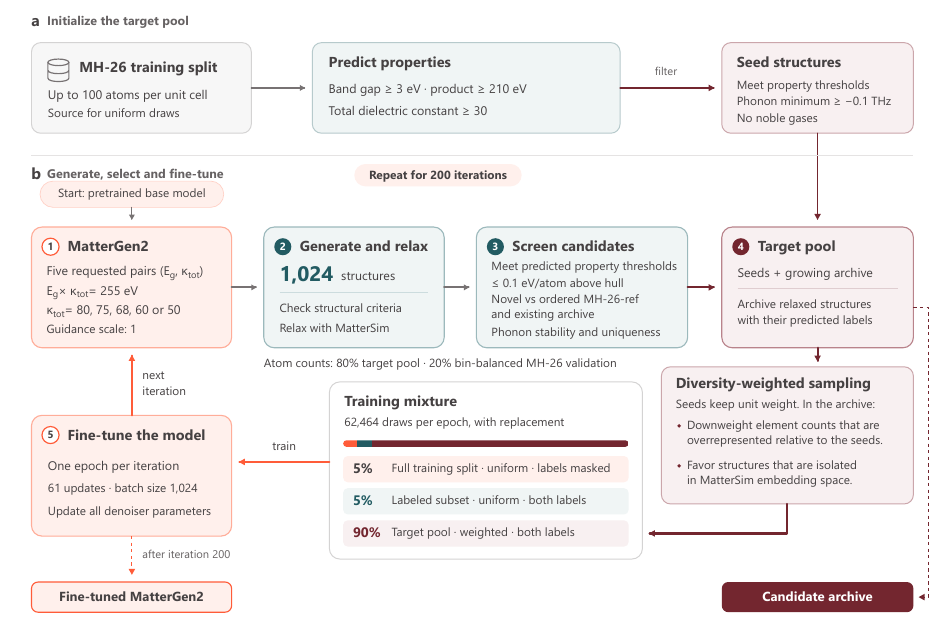}
    \caption{\textbf{Iterative fine-tuning of \mgtwo for high-$\kappa$ dielectrics.}
    \textbf{(a)} The seed structures from \dtwo meet the predicted property thresholds in \cref{eq:dielectric-ft-thresholds}, pass the phonon screen, and contain no noble gases.
    \textbf{(b)} We request five pairs of band gap and total dielectric constant with the same product ($255$~eV) but select candidates using their predicted properties. Relaxed structures that pass all filters enter the archive with their predicted properties as training labels. During fine-tuning, seeds retain unit weight. Archive weights downweight overrepresented element counts and favor structures that are isolated in MatterSim embedding space (\cref{eq:dielectric-ft-replay}).}
    \label{fig:iterative_finetune}
\end{figure}

In the high-$\kappa$ dielectric search (\cref{sec:multi-prop}), each fine-tuning iteration starts by sampling and screening new candidates. We then update \mgtwo using the candidates accepted so far together with examples from \dtwo (\cref{fig:iterative_finetune}).

\paragraph{Conditioning the base model.}
We condition the 500M \mgtwo base model on the band gap $E_g$ and the total dielectric constant $\kappa_{\mathrm{tot}}$. We use their product to select candidates but do not supply it as a third condition. We standardize $E_g$ and $\log_{10}(1+\kappa_{\mathrm{tot}})$ using the available labels in \dtwo. We encode each standardized value with sinusoidal features and add a separate linear projection of each encoding to the diffusion-time embedding. We initialize both projections to zero, so the conditions do not change the pretrained denoiser's predictions before the first update. For unconditional training examples, we set both property embeddings to zero.

\paragraph{Selecting seed structures.}
We use the band gap predictor and the geometric-mean dielectric estimate of \cref{app:property-predictors} to identify training structures in the target region. Their predicted band gap $\widehat E_g$ and total dielectric constant $\widehat\kappa_{\mathrm{tot}}$ must satisfy
\begin{equation}
    \widehat E_g \geq 3~\mathrm{eV}, \qquad
    \widehat\kappa_{\mathrm{tot}} \geq 30, \qquad
    \widehat E_g\,\widehat\kappa_{\mathrm{tot}} \geq 210~\mathrm{eV}.
    \label{eq:dielectric-ft-thresholds}
\end{equation}
We select seed structures from \dtwo that meet these thresholds, contain no noble gases, and have a minimum phonon frequency of at least $-0.1$~THz according to MatterSim. During fine-tuning, we keep an archive of accepted generated structures, initially empty. We fine-tune on the seeds and the archive together, but only the generated structures count as hits.

\paragraph{Sampling targets and atom counts.}
In each iteration, we generate 1,024 structures with the current model and the reverse sampler of \cref{app:model-sampling}. We set the classifier-free guidance \cite{ho2022classifierfree} scale to one, so the sampler uses the conditional prediction directly. Over the course of fine-tuning, we use five target pairs $(E_g^\star/\mathrm{eV},\kappa_{\mathrm{tot}}^\star)$ equally often:
\[
    (3.1875,80),\quad (3.4,75),\quad (3.75,68),\quad (4.25,60),\quad (5.1,50).
\]
The pairs trade off band gap against total dielectric constant at the same figure of merit, $E_g^\star\,\kappa_{\mathrm{tot}}^\star=255~\mathrm{eV}$. A candidate need not reproduce its requested pair: we apply \cref{eq:dielectric-ft-thresholds} to its predicted properties.

We exclude noble gases during generation. To choose the number of atoms, we draw from the empirical distribution of the seeds and the current archive with probability 80\%, counting each structure once. With the remaining 20\% probability, we choose one of the five 20-atom bins up to 100 atoms uniformly and draw the atom count from the distribution of the held-out validation split (\cref{app:train-ref-data}) within that bin.

\paragraph{Selecting generated structures.}
We first discard structures that fail the structural criteria of stability (\cref{app:stability}), contain elements outside H--Bi (excluding Tc and Pm), or contain more than seven distinct elements. We relax the positions and cell with MatterSim, first with \gls{FIRE} \cite{guenole2020assessment} (up to 100 steps, force threshold $0.1$~eV/\AA{}) and then with \gls{LBFGS} \cite{liu1989limited} without symmetry constraints (up to 2,000 steps, force threshold $10^{-5}$~eV/\AA{}). Of the converged structures, we retain those whose predicted properties meet \cref{eq:dielectric-ft-thresholds} and whose MatterSim energy lies no more than $0.1$~eV/atom above the reference hull. We then use disorder-aware matching within each chemical system to discard relaxed structures that match an archive member or a structure of \dtworef, as for \gls{SUN} (\cref{app:novelty-uniqueness}).

The $\Gamma$-point phonons used to predict the ionic dielectric constant do not test for instabilities away from $\Gamma$. For candidates passing the preceding filters, we therefore calculate finite-displacement phonons with MatterSim forces. We discard candidates if the calculation fails or the lowest frequency over the sampled wave vectors is below $-0.1$~THz. To remove duplicates within an iteration, we consider the remaining candidates in generation order and keep a structure only if it does not match an earlier structure retained in the same chemical system. We add the relaxed structures to the archive with their predicted band gaps and total dielectric constants as training labels. No new \gls{DFT} calculations enter the fine-tuning loop.

\paragraph{Training mixture and optimization.}
Approximately 90\% of the examples in each fine-tuning epoch come from the seeds and the archive, with both predicted property labels supplied. We give each seed unit weight and weight archived structures as in \cref{eq:dielectric-ft-replay}. To regularize fine-tuning towards the original \dtwo distribution, we draw 5\% of examples uniformly from \dtwo with both conditions masked, and 5\% uniformly from the subset with both labels available. We supply both labels for the latter examples so the model can learn how crystal structure varies with band gap and total dielectric constant beyond the target region. After each archive update, we draw one epoch (62,464 examples) with replacement and shuffle the examples.

We update all denoiser parameters, including the new conditioning projections, using the diffusion objective of \cref{app:model-diffusion}. We use StableAdamW \cite{wortsman2023stable} with a constant learning rate of $10^{-5}$, $\beta_1=\beta_2=0.9$, $\epsilon=10^{-15}$, and no weight decay. We clip gradients by value at $0.3$. A global batch size of 1,024 (32 structures on each of 32 GPUs) gives 61 updates per epoch. Over 200 iterations, we generate 204,800 candidates and perform 12,200 optimizer updates.

\paragraph{Diversity weighting of archived structures.}
We weight the generated training examples to avoid repeatedly drawing similar structures. The weights favor structures with few close neighbors in MatterSim embedding space and downweight element counts that are overrepresented relative to the seeds. Let $M$ be the archive size, $m_c$ the number of archived structures with $c$ distinct elements, and $p_c$ the fraction of seeds with that element count. We smooth the archive frequencies towards $p_c$ to obtain $\widetilde p_c$. For a structure $i$ with $c_i$ distinct elements, the count correction $u_i$ and sampling weight $w_i$ are given by
\begin{equation}
    \widetilde p_c=\frac{m_c+5p_c}{M+5},\qquad
    u_i=\max\!\Bigl(0.005,\min\!\bigl(1,\frac{p_{c_i}}{\widetilde p_{c_i}}\bigr)\Bigr),\qquad
    w_i=\frac{M\,u_i^\alpha\exp(\beta s_i)}{\sum_{j=1}^{M}u_j^\alpha\exp(\beta s_j)}.
    \label{eq:dielectric-ft-replay}
\end{equation}
To measure how isolated a structure is, we average the MatterSim atom features within its relaxed cell and normalize the resulting vector to unit length. For each structure we take the mean log cosine distance to its 5th, 10th, and 20th nearest neighbors among the other archived structures. We use the farthest available neighbor if a rank exceeds the number of neighbors, and bound distances below by $10^{-8}$ before taking logarithms. We center these scores at their median and divide by the normal-consistent median absolute deviation ($1.4826\times\mathrm{MAD}$). The factor $1.4826$ is the reciprocal of the 75th percentile of the standard normal distribution, to four decimal places. If the median absolute deviation vanishes, we use the standard deviation instead. We clip the standardized score $s_i$ to $[-3,3]$, setting $s_i=0$ if all scores are equal or no neighbor is available.

As the archive grows, we adjust $\alpha$ and $\beta$ to limit how much sampling probability any one structure receives. Let $\pi_i=w_i/M$ be the probability of drawing structure $i$ conditional on drawing from the archive. With the count correction alone ($\beta=0$), we choose the largest $\alpha\in[0,1]$ for which no $\pi_i$ exceeds $20/M$ and the normalized effective sample size $1/(M\sum_i\pi_i^2)$ is at least 0.2. Holding $\alpha$ fixed, we choose the largest $\beta\in[0,32]$ that satisfies the same probability cap and keeps the normalized effective sample size at or above 0.1. The archive weights have mean one, so these corrections change which generated structures we draw without changing the total weight of the archive relative to the seeds.

\begin{figure}[!htb]
    \centering
    \includegraphics[width=16cm]{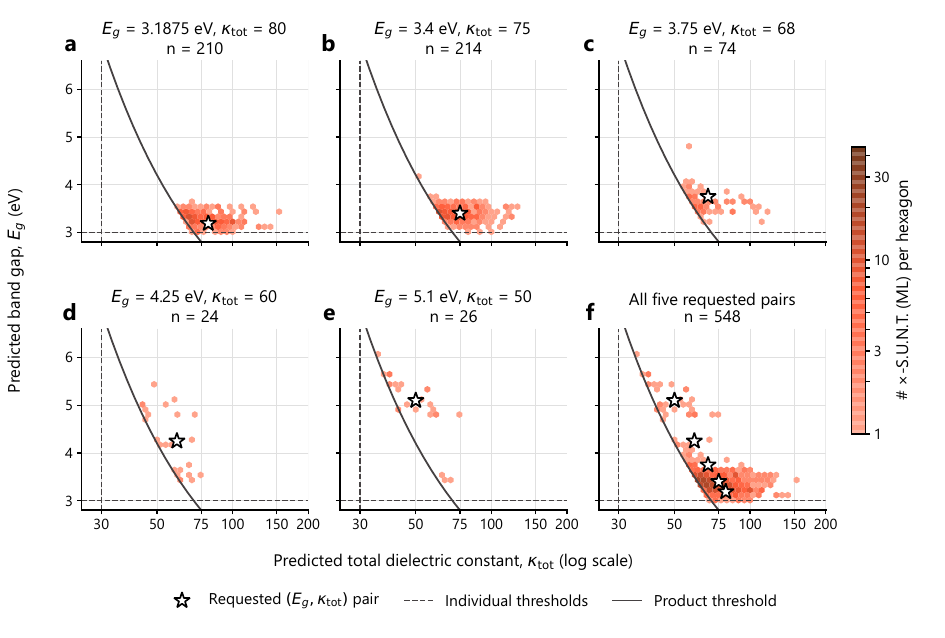}
    \caption{\textbf{Predicted band gaps and total dielectric constants of \sunxt structures from fine-tuned \mgtwo.}
    \textbf{(a--e)} We show the 548 of 10,240 newly generated structures that meet the predicted property thresholds, pass the energetic and dynamical stability checks and the charge-balance check, and are novel and unique across chemical systems (\cref{fig:high_K_dielectrics}(b)). Each panel shows one requested property pair (star). Dashed lines mark the individual thresholds for band gap and total dielectric constant; the solid curve marks their product threshold of 210~eV.
    \textbf{(f)} All five requests pooled. Color gives the number of structures per hexagon on the same logarithmic scale in every panel.}
    \label{fig:dielectric-target-hexbins}
\end{figure}

\paragraph{Sampling from the fine-tuned model.}
To compare the five property requests after fine-tuning, we generate 10,240 new structures with the final model at classifier-free guidance scale one (512 structures for each of 20 random seeds). Using predicted properties, we find 548 \sunxt structures (\cref{fig:high_K_dielectrics}(b)). From the lowest to the highest requested band gap, their median predicted band gap increases from 3.28 to 5.07~eV, while their median predicted total dielectric constant decreases from 78.5 to 48.6 (\cref{fig:dielectric-target-hexbins}(a--e)). The two lowest requested band gaps account for 424 of these structures (77\%; \cref{fig:dielectric-target-hexbins}(a, b)).

\paragraph{Baselines.} \label{app:high-k-baselines}
For fine-tuned \mgone (\dtwo), we follow the non-iterative fine-tuning of \citet{zeni2025generative}. Starting from the \mgone (\dtwo) base model of \cref{app:unconditional}, we add property adapters for the predicted band gap and total dielectric constant of \cref{app:property-predictors} and fine-tune all parameters on \dtwo, using the standardized $E_g$ and $\log_{10}(1+\kappa_{\mathrm{tot}})$ as conditions and dropping both conditions for 20\% of the examples. We use Adam with a learning rate of $10^{-5}$, a global batch size of 1,024, and gradient clipping by value at $0.3$, and train for 12,200 updates, the same number as for \mgtwo. Unlike for \mgtwo, no generated structures enter the training data. We then generate 10,240 structures (320 for each of 32 random seeds) at classifier-free guidance scale 2, all conditioned on $(E_g^\star/\mathrm{eV},\kappa_{\mathrm{tot}}^\star) = (3.4, 75)$, with atom counts drawn as in the first iteration of \mgtwo, and screen them as described above.

For GPT-6.2 Astra, we run an autonomous design campaign in the GitHub Copilot command-line interface and with high reasoning, with the screening pipeline above as an oracle. A task file gives the model the selection criteria above, the input rules (ordered, non-triclinic structures with 1 to 100 atoms and fewer than eight elements, made of elements from H to Bi except Tc, Pm, and the noble gases), a budget of 50 batches of 1,024 structures or 3.5 days, whichever comes first, and the allowed resources. The model may use its own knowledge, CPU code that it writes itself with NumPy, SciPy, pymatgen, ASE, Spglib, PyXtal, SMACT, and Matminer, the seed structures, the labeled \dtwo structures, and the oracle feedback. It may also train simple surrogate models from scratch on these data to rank its own candidates. It may not use MatterGen or any other generative model, pretrained machine learning models outside the oracle, the results of other models, or the internet, and network access is blocked. Before each batch, the model analyzes the feedback of the oracle and writes a strategy note itself; automating the loop is not allowed. The campaign reached the imposed limit after ten batches (10,240 structures). We evaluate these structures in the same way as those of the other two models.

\paragraph{Checking charge balance.}
Before \gls{DFT} validation, we check that each candidate admits a charge-balancing combination of common oxidation states from pymatgen \cite{ong2013python, george2026pymatgen}, allowing mixed oxidation states for a single element. We found that this check is a good proxy for whether a material has a non-zero band gap.

\paragraph{\gls{DFT} validation of high-$\kappa$ candidates.}
To validate selected high-$\kappa$ candidates, we first apply the \gls{MP} \texttt{DoubleRelaxAndStatic} protocol (i.e., spin-polarized \gls{PBE}(+U)), as used for the \gls{DFT} relaxations of \dtworef (\cref{app:train-ref-data}). On the resulting relaxed geometry, we compute the band gap at the same level of theory as the training labels (i.e., spin-polarized \gls{PBE}(+U), \cref{app:property-predictors}). Following \citet{grossmann2026manybody}, we report the smallest band gap found across a high-symmetry k-point path~\cite{hinuma2017bandstructure} and a sequence of successively refined uniform three-dimensional k-point grids. We stop refining when the reported gap changes by less than 25~meV.

For the dielectric calculations, we start from the same \gls{PBE}(+U)-relaxed geometry and run a separate \texttt{DoubleRelaxAndStatic}-like calculation with non-spin-polarized PBEsol \cite{perdew2008pbesol}, consistent with the $\kappa_{\mathrm{tot}}$ training labels (\cref{app:property-predictors}). Because the ionic dielectric response of candidates with soft phonon modes is sensitive to numerical convergence, we use tighter settings throughout the dielectric workflow than in the standard \gls{MP} protocol: a plane-wave cutoff energy of $680$~eV and \texttt{KSPACING} set to 0.2~\AA$^{-1}$, as in MP-ALOE~\cite{kuner2025mpaloe}, together with force tolerances of 0.2~eV/\AA{} for the first relaxation step and 0.001~eV/\AA{} for the second, following \citet{kumagai2021oxygen}. For structures with a PBEsol band gap of at least 0.1~eV, we first calculate the electronic dielectric tensor using \gls{DFPT}~\cite{baroni1986dielectric,gonze1997dynamical}. We calculate the ionic dielectric tensor following \citet{takigawa2026physics}, using \gls{BEC}s obtained by \gls{DFPT} and force constants fitted with symfc~\cite{seko2024projector} to PBEsol forces computed for 0.01~\AA{} displacements generated with phonopy~\cite{togo2023implementation}. We exclude structures whose lowest optical $\Gamma$-point phonon frequency is below 0.2~THz~\cite{takigawa2026physics}.

\begin{figure}[!htbp]
    \centering
    \includegraphics[width=16cm]{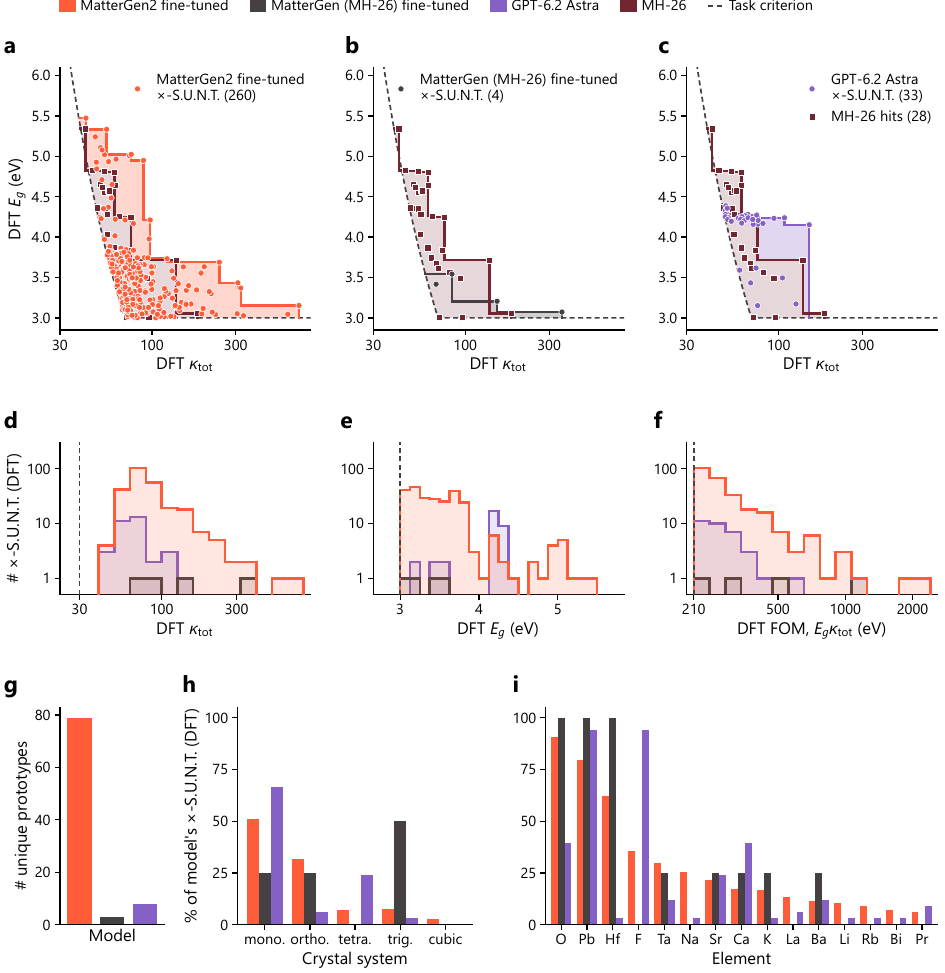}
    \caption{\textbf{\gls{DFT}-validated \sunxt structures of the high-$\kappa$ dielectric task by model.}
    We compare the 260, 4, and 33 \gls{DFT}-validated \sunxt structures of fine-tuned \mgtwo, fine-tuned \mgone (\dtwo), and GPT-6.2 Astra from \cref{fig:high_K_dielectrics}(b).
    \textbf{(a--c)} \gls{DFT} total dielectric constant and band gap of the \sunxt structures of \textbf{(a)} fine-tuned \mgtwo, \textbf{(b)} fine-tuned \mgone (\dtwo), and \textbf{(c)} GPT-6.2 Astra. Solid lines show the Pareto front of the model's structures and of the 28 charge-balanced \dtwo structures of \cref{fig:high_K_dielectrics}(b) whose \gls{DFT} properties meet the property thresholds (dark red squares). Shading marks the part of the target region that each front dominates, and the dashed line bounds the target region.
    \textbf{(d--f)} Number of structures as a function of the \gls{DFT} \textbf{(d)} total dielectric constant, \textbf{(e)} band gap, and \textbf{(f)} figure of merit $E_g\,\kappa_{\mathrm{tot}}$. Dashed lines mark the property thresholds ($\kappa_{\mathrm{tot}} \geq 30$, $E_g \geq 3$~eV, $E_g\,\kappa_{\mathrm{tot}} \geq 210$~eV).
    \textbf{(g)} Number of unique species-agnostic prototype labels among each model's structures.
    \textbf{(h)} Crystal family of the disorder-aware space group, as a percentage of each model's structures. Crystal families without any structures are omitted.
    \textbf{(i)} Percentage of each model's structures containing each of the 15 elements that occur most often across all three models.}
    \label{fig:supplementary_high_k_dielectric_dft_hits_by_model}
\end{figure}

\paragraph{Comparison of \gls{DFT}-validated structures.}
\Cref{fig:supplementary_high_k_dielectric_dft_hits_by_model} compares the \gls{DFT}-validated \sunxt structures of the three models from \cref{fig:high_K_dielectrics}(b). 
\cref{fig:supplementary_high_k_dielectric_dft_hits_by_model}(a--c) compares the Pareto front of each model's structures in \gls{DFT} total dielectric constant and band gap with that of the 28 charge-balanced \dtwo structures whose \gls{DFT} properties meet the property thresholds (\cref{fig:high_K_dielectrics}(b)). The structures of fine-tuned \mgtwo dominate 8 of the 9 \dtwo structures on this front, and 47 of the 260 structures are not dominated by any of the 28 \dtwo structures. For GPT-6.2 Astra, the corresponding numbers are 2 of 9 and 10 of 33, and for fine-tuned \mgone (\dtwo), 1 of 9 and 2 of 4.
The 260 structures of fine-tuned \mgtwo span a broader property range than the 33 structures of GPT-6.2 Astra (\cref{fig:supplementary_high_k_dielectric_dft_hits_by_model}(d--f)), reaching \gls{DFT} total dielectric constants up to 687 (versus 149), band gaps up to 5.5~eV (versus 4.4~eV), and figures of merit up to 2,165~eV (versus 620~eV). The structures of fine-tuned \mgtwo and GPT-6.2 Astra have 79 and 8 distinct species-agnostic prototypes (30\% and 24\% of their structures, respectively), and the 4 structures of fine-tuned \mgone (\dtwo) have 3 (\cref{fig:supplementary_high_k_dielectric_dft_hits_by_model}(g)). Most structures of fine-tuned \mgtwo and GPT-6.2 Astra are monoclinic or orthorhombic (\cref{fig:supplementary_high_k_dielectric_dft_hits_by_model}(h)), and most contain Pb (80\% for \mgtwo and 94\% for GPT-6.2 Astra). However, the models use different chemistries (\cref{fig:supplementary_high_k_dielectric_dft_hits_by_model}(i)): 91\% and 62\% of the \mgtwo structures contain O and Hf, respectively, whereas 94\% of the GPT-6.2 Astra structures contain F and only 3\% contain Hf.

\end{document}